\documentclass[sigconf,nonacm]{acmart}
\setcopyright{none}
\AtBeginDocument{%
  }

\setcopyright{acmlicensed}
\copyrightyear{2027}
\acmYear{2027}
\acmDOI{XXXXXXX.XXXXXXX}

\acmConference[CHI '27]{CHI Conference on Human Factors in Computing Systems}{May 10--14,
  2027}{Pittsburgh, PA, USA}

\acmISBN{978-1-4503-XXXX-X/2018/06}

\usepackage{multirow}
\usepackage{booktabs}
\usepackage{longtable}
\usepackage{array}
\usepackage{adjustbox}
\usepackage{tabularx}
\usepackage{float}
\usepackage{makecell}
\usepackage{listings}
\usepackage{nicematrix}
\usepackage{colortbl}
\usepackage{tcolorbox}
\usepackage{xcolor}
\usepackage[dvipsnames]{xcolor}
\usepackage{graphicx}
\usepackage[toc,page]{appendix}
\usepackage[inline]{enumitem}
\newcommand{\sysname}{\textsc{Memento}}

\begin{document}

\title{Remember Me, But Not Like That: Exploring User Expectations of Agent Memory in Design Collaboration Across Sessions}

\author{Hyunseung Lim}
\affiliation{
    \department{Department of Industrial Design}
    \institution{KAIST}
    \country{Daejeon, Republic of Korea}
}
\email{charlie9807@kaist.ac.kr}

\author{Sunmyeong Lee}
\affiliation{
    \department{Department of Art \& Technology}
    \institution{Sogang University}
    \country{Seoul, Republic of Korea}
}
\email{sunnie@sogang.ac.kr}

\author{Kihoon Son}
\affiliation{
    \department{School of Computing}
    \institution{KAIST}
    \country{Daejeon, Republic of Korea}
}
\email{kihoon.son@kaist.ac.kr}

\author{Taewan Kim}
\affiliation{
    \department{School of Convergence}
    \institution{Sungkyunkwan University}
    \country{Seoul, Republic of Korea}
}
\email{twkim24@gmail.com}

\author{Hwajung Hong}
\affiliation{
    \department{Department of Industrial Design}
    \institution{KAIST}
    \country{Daejeon, Republic of Korea}
}
\email{hwajung@kaist.ac.kr}

\renewcommand{\shortauthors}{Lim et al.}

\begin{abstract}
As design collaboration with LLM-based agents continues across sessions, agent memory is increasingly important for carrying forward users' work practices and preferences. However, information accumulated in memory can be accurate without matching what users want remembered, which may hinder sustained collaboration. We developed \sysname{}, a technology probe that lets users compare the memories the agent retained with what they wanted remembered and record how they want to resolve mismatches. In a two-week, nine-session study with 20 participants experienced in visual interface design, we observed mismatches between their expectations and what was stored: misinferences of what they meant or intended, generalizations beyond the context, loss of specifics they wanted remembered, and omissions of information the memory structure could not capture. We discuss design considerations for addressing these mismatches by surfacing how memory shapes the work, structuring memory around how it is applied, and supporting intervention while limiting the burden of inspection.
\end{abstract}




\maketitle

\section{Introduction}
As collaboration between users and LLM-based agents continues across sessions and projects, carrying context from earlier interactions into subsequent tasks has become increasingly important~\cite{kobiella2025when, huang2026personalized, li2026vibe}. This continuity is particularly significant in design work, where the problem and its possible solutions evolve together, allowing earlier decisions and their underlying rationale to shape the criteria that guide later work~\cite{son2024demystifying, yuan2026towards, chen2025genui, choi2026ideablocks}. In such long-term collaboration, users expect an agent to remember what matters to them, such as how they work and what they prefer, and to tailor its responses accordingly~\cite{jones2025users, chen2026relational}.

Memory is regarded as a key component that lets the agent meet this expectation, carrying forward what it has learned without the user having to explain it again~\cite{xu2026personalized, du2026memory}. What memory carries forward includes a growing set of natural-language assertions about the user, written by the agent~\cite{dash2026algorithmic, ding2026alwayson}, and in design collaboration, it often also includes what the user made and the edit history that led to it~\cite{lim2026understanding, son2026clearfairy, xu2026duetUI, peng2026designtrace}. These design interactions provide cues about users' preferences, intentions, and work practices. For example, users may implicitly express their preferences by choosing among alternatives or editing agent-generated artifacts~\cite{barke2023grounded, gao2024aligning, park2024we}, while some preferences remain unarticulated~\cite{gmeiner2025intent, son2026when}. The agent can infer assertions about the user from these interactions~\cite{shaikh2025creating}, but an action alone may not establish whether it reflects an enduring preference, a requirement of the current project, or a tentative choice. When these assertions are inaccurate or retrieved out of context, they can lead the agent to misread later requests and produce artifacts that do not align with the user's expectations~\cite {chen2026relational, zhang2025understanding}.

Prior work on agent memory has sought to infer the user more accurately~\cite{dash2026algorithmic}, ask whether an inferred memory is correct~\cite{shaikh2025creating}, and determine how long it should remain~\cite{jones2025users, monteiro2026llm, zhang2025understanding}. Rather than relying on the agent's inference alone, other work has proposed letting users shape the store directly, specifying context before a session~\cite{palani2025orchid, zhou2025rescriber} or acting on one memory at a time to change what it says, delete it, or keep the agent from using it~\cite{huang2023memory, anthropic2026memory, vaithilingam2025semantic, yen2024memolet}. While these efforts aim at a memory that captures the user faithfully, information accumulated in memory can be accurate without matching what users want remembered. Users have judged some accurate inferences to be things the agent had no need to know~\cite{monteiro2026llm}, and what an action reveals about the user depends on the context in which it occurred~\cite{kim2025cupid}. A memory can therefore be true of the user yet be applied in contexts where the user did not intend it, potentially at a cost to the work that the user bears but rarely sees~\cite{huang2026controllable, pink2025position, xiong2026memory}. Such contexts change as collaboration moves from one project to the next, and users may also reconsider what they want remembered as they take on new tasks and inspect what the agent has retained. Judging which information should remain in memory is thus more complex than checking whether it is true, and how users make this judgment about memory accumulated from their own work can be observed only over repeated sessions. Yet users have so far judged memories prepared in advance or drawn from a single day of their own use~\cite{monteiro2026llm, vaithilingam2025semantic, yen2024memolet}, so what users judge a memory on once it has accumulated from their own work, and whether the operations they are offered align with those judgments, remains unclear.

We developed \sysname{}, a technology probe~\cite{hutchinson2003technology} in which users collaborate with an agent on visual interface design across multiple sessions, compare what the agent's memory retains with what they want remembered, and record how they want mismatches resolved. In a two-week study, 20 participants experienced in visual interface design each completed nine sessions spanning three types of website design tasks, with a different client in each session, allowing us to examine what the agent’s memory carried forward across changing project contexts. After each session, participants described what they wanted remembered before inspecting what the agent had retained, then reported the mismatches they found and were able to intervene by activating or deactivating individual memories. In a post-study interview, we went over each participant's memory and review responses with them to understand the reasons behind these mismatches and interventions.

Our contribution is threefold:
\begin{itemize}
  \item \sysname{}, a technology probe in which users collaborate on visual interface design with an agent that accumulates memory across sessions, allowing them to inspect and intervene in the memory the agent builds from their collaboration.
  \item Findings from a two-week, nine-session study with 20 participants on what users want an agent to remember in visual interface design, what mismatches arise between that and what the agent's memory retains, and how users intervene as memory accumulates.
  \item Design implications for an agent's memory in design collaboration across sessions, namely surfacing how memory shapes the work, structuring the unit of memory around what is applied, and supporting intervention against the burden of inspection.
\end{itemize}
\section{Related Work}
\subsection{Memory for LLM Agents}
Recent advances in large language models have given rise to LLM-based agents, which use these models as their core to perceive the environment and act within it~\cite{xi2025rise, wang2024survey}. Because LLMs have a limited context window, these agents lose information as inputs grow longer~\cite{packer2024memgpt}. To overcome these limits, prior work has proposed equipping agents with a memory~\cite{sumers2024cognitive, packer2024memgpt}, a component that keeps information from past interactions in an external store for later retrieval~\cite{sumers2024cognitive, wang2024survey, wu2025human, zhang2025survey}. To organize this memory, researchers have drawn on human memory, separating short-term memory in the context window from long-term memory in the external store~\cite{wu2025human, sumers2024cognitive}, where episodic memory records past interactions and semantic memory holds knowledge distilled from them, such as facts about the user and the world~\cite{sumers2024cognitive, rasmussen2025zep}.

To build such a memory, prior work has divided the process into three stages: constructing it from interactions, managing what accumulates, and retrieving what is relevant~\cite{wu2025human, zhang2025survey, du2026memory}. In the construction stage, the memory system decides what to retain from an interaction and writes it to the store, often using an LLM to extract facts or tag each record with keywords and context~\cite{rasmussen2025zep, xu2025amem}. In the management stage, it summarizes, consolidates, and deletes accumulated memories, updating them as new ones arrive~\cite{chhikara2025mem0} or forgetting those that have not been used~\cite{zhong2024memorybank, sun2026hmem}. In the retrieval stage, it selects memories relevant to the current query and injects them into the prompt, typically by embedding similarity, sometimes weighted by recency and importance~\cite{park2023generative, du2026memory}.

These systems are evaluated on whether the agent can retrieve what it needs from earlier interactions. Prior work has assessed this through question answering over long conversations~\cite{chhikara2025mem0, sun2026hmem, xu2025amem}, benchmarks that test the retention of information across sessions~\cite{wu2025longmemeval}, and ratings of whether a deployed agent correctly uses relevant context~\cite {openai2026dreaming}. Such evaluations, however, establish only whether the agent finds what it stored, not whether it recognizes what is worth remembering to the user~\cite{mehri2026multisession}. Instead, what the agent retains is decided by criteria fixed in advance, such as recency, frequency of use, and LLM-assigned importance~\cite{park2023generative, zhong2024memorybank}, or by what the agent provider defines as good memory~\cite{openai2026dreaming}, and rarely by what the user wants remembered. Yet what is worth keeping depends on the individual user and the context in which a preference arose, a judgment that a fixed criterion applied uniformly cannot make on their behalf. Rather than refining these criteria, our study focuses on what a particular user wants the agent to remember.

\subsection{User Perceptions and Experiences of Agent Memory}
As long-term memory has been deployed in widely used agents such as ChatGPT~\cite{openai2026dreaming} and Claude~\cite{anthropic2026memory}, research has begun to examine how users perceive an agent's memory and what they experience with it~\cite{jo2024understanding, chen2026relational, zhang2025understanding, jones2025users}. These studies found that the effects of memory users noticed first were relational. When the agent carried what users had said into later conversations, users experienced this as being remembered~\cite{jo2024understanding, chen2026relational}, and ChatGPT users described such an agent in terms of friendship and belonging~\cite{chen2026relational}.

While users valued being remembered, they did not want the agent to remember everything. They were aware that the agent's memory, unlike a person's, does not forget~\cite{chen2026relational}, and weighed what personalization gave them against what a record of themselves cost them in privacy~\cite{zhang2025understanding}. What the agent brought back from that record also mattered, as users of CareCall, a public health chatbot, became less comfortable disclosing when it repeatedly raised conditions that would not change, such as chronic illness~\cite{jo2024understanding}. This selectivity became harder to satisfy as collaboration extended across tasks and projects. Users wanted the agent to carry over how they work and what they prefer~\cite{jones2025users, zhang2025understanding}, yet wanted memories from different projects kept separate~\cite{jones2025users, zhang2025understanding}. They also distinguished among kinds of facts about themselves, accepting that the agent remembers how they write but not their family relationships~\cite{jones2025users, monteiro2026llm}.

Existing agents, however, rarely retain memories with this selectivity, since the agent itself decides what to retain by criteria of its own rather than by what each user individually values. An analysis of memories stored by a widely used agent found that most were created without the user's request and that about half captured psychological states such as the user's preferences and intentions~\cite{dash2026algorithmic}. Users reported that the agent kept trivial items unrelated to their purposes~\cite{jones2025users} or excessively detailed ones~\cite{chen2026relational}. Memories also reached further than users intended, as when a request made in one task persisted as a preference beyond it~\cite{jones2026storage} or requirements from an earlier task carried over into later work~\cite{zhang2025understanding}. Users noticed such mismatches mainly when a memory surfaced in a later response~\cite{jones2026storage}, and asked to see their memories and correct them~\cite{chen2026relational, zhang2025understanding}. These studies thus establish that expectations and stored memories diverge, but not where that divergence arises. We explore what users want the agent to remember over time and examine where the agent's memory departs from it.

\subsection{Inferring What to Retain about the User in Design Collaboration}

Studies of collaboration with LLM-based agents have found that what users wanted carried forward was primarily their way of working and their preferences~\cite{jones2025users, zhang2025understanding}. In design collaboration, designers also wanted the agent to carry forward decisions already made and the reasons behind them, which often remain tacit~\cite{chen2025genui, son2024demystifying, son2026clearfairy}, and expected generated designs to stay consistent with a team's design system or an organization's style~\cite{chen2025genui, li2026vibe, yuan2026towards}. These preferences and decisions are conveyed to the agent through actions rather than statements, such as edits to drafted text~\cite{gao2024aligning}, corrections to an assistant’s responses~\cite{liu2025user}, selections among design options~\cite{park2024we}, and direct manipulation of a generated interface~\cite{xu2026duetUI}.

Prior work has accordingly sought to infer these preferences from the interaction rather than to elicit them from the user~\cite{shaikh2025creating, son2026clearfairy, son2026when, xu2026personalized}. Where earlier user-adaptive systems filled a fixed set of attributes from a few designed signals~\cite{fischer2001user, kobsa2001generic}, LLM-based agents maintain a natural-language description of the user built from whatever the interaction contains and revised as it continues~\cite{xu2026personalized, shaikh2025creating, westhausser2025enabling}. Agent memory is one store for this description~\cite{xu2026personalized, westhausser2025enabling}, and its construction has an LLM judge what matters in a conversation and record it. Design tools likewise infer the rationale behind users' decisions~\cite{son2026clearfairy} or treat edits to generated output as feedback~\cite{son2026when}, and GUM infers propositions about the user from observations of computer use alone and revises them as new observations arrive~\cite{shaikh2025creating}. Whether called memory or a user model, this representation determines what the agent carries forward about the user, and it is evaluated by whether the inference was correct, that is, whether the user actually held that preference~\cite{shaikh2025creating}.

While these approaches establish what the user preferred, whether to retain an inferred preference beyond the project in which it arose is a separate judgment. The same action may reflect a lasting way of working or an accommodation to the task at hand, since preferences revealed in interaction depend on their context~\cite{kim2025cupid}. In design, where the knowledge an action reveals depends on the element it concerns and the purpose it serves~\cite{son2024demystifying}, designers wanted intents that reflected their overall preferences and could be reused across projects, while keeping those tied to a single idea within it~\cite{choi2026ideablocks}. Users also objected to inferences drawn from a narrow window of observation, which they saw as reflecting only who they were at that moment~\cite{zhao2026behavior}. Likewise, they did not want a single mention treated as a stable fact about them, and wanted inferences useful only within a single chat or task to expire with that task~\cite {monteiro2026llm}. Whether a preference should persist is thus the user's judgment, which a single action does not determine, and whether the agent's judgment on the user's behalf matches the user's own has not been examined.

\subsection{User Intervention in Agent Memory}
Following the tradition of scrutable user models, in which users can inspect and correct the model a system holds of them~\cite{kay2013creating}, prior work has proposed a range of tools for intervening in the memory of LLM agents, which differ in the point in the memory pipeline at which the user intervenes~\cite{kim2026metaphors}. The most basic approach is simply to make memory visible for users to inspect. Seeing a chatbot's memories and how it updated and retrieved them eased the privacy concerns that arose when it revealed that it remembered its users~\cite{yan2025remembering}. Before storage, users can specify context about themselves and their projects~\cite{palani2025orchid} or replace or abstract personal information before it reaches the agent~\cite{zhou2025rescriber}. After memories are formed, research tools and widely used agents let users hide, edit, delete, or summarize individual memories~\cite{huang2023memory, anthropic2026memory}, and Semantic Commit checks each edit against the entire intent specification for conflicts while keeping edits to a single item~\cite{vaithilingam2025semantic}. At the moment memory is used, users can choose which past conversations to reference~\cite{yen2024memolet} or how much the agent relies on its memory~\cite{huang2026controllable}. Across these points, intervention consists of correcting retained memory to fit the user's intent or selecting what to use, through a set of operations fixed in advance.

While these operations let users correct what a memory says or choose what to use, the mismatches users find as memory accumulates from their own interaction may lie elsewhere, in whether a memory that is true of them should be applied at all~\cite{jones2026storage, monteiro2026llm}. Whether the operations provided meet such judgments has rarely been examined. Laboratory studies had participants perform the given operations within a single session, on memories the researchers had prepared~\cite{vaithilingam2025semantic} or on conversations the participants had produced the day before~\cite{yen2024memolet}, and longer deployments focused on inference accuracy~\cite{shaikh2025creating} or on the effect of memory on the relationship~\cite{jiang2026recallbot}, with users taking up the memory controls offered to them only sparingly~\cite{jiang2026recallbot}. People also rarely correct inferences about themselves even when allowed to~\cite{warshaw2015can}, so whether the control users have asked for translates into action remains open. Where intervention was observed in interviews, users split and deleted conversations not to organize stored memories but to influence how the agent retrieved and interpreted them~\cite{jones2026storage}, so the operations provided and the points at which users want to intervene may not coincide. Through \sysname{}, we observe, session after session, each memory the agent holds alongside the interaction it came from and the user's judgment on whether it should remain. We examine what users act on, what they leave to the agent, and how they want the mismatches they find resolved as memory accumulates.
\begin{figure*}[]
  \includegraphics[width=\textwidth]{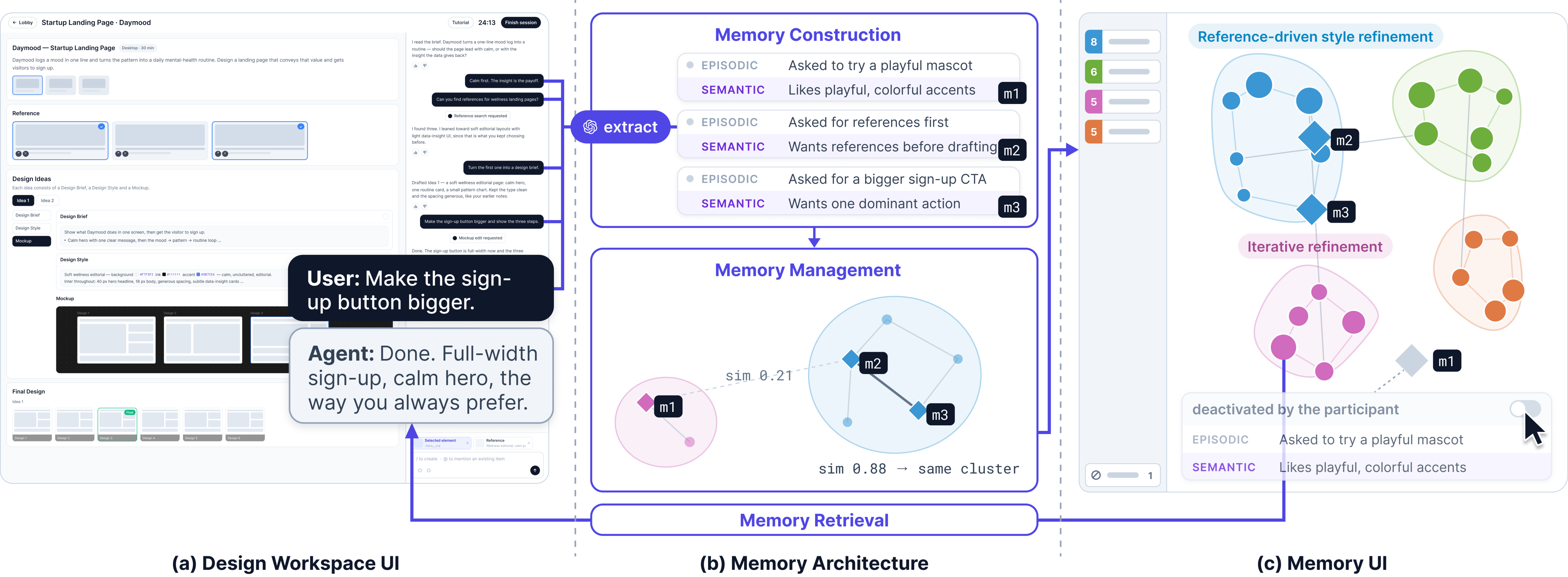}
  \caption{Overview of \sysname{}. (a) In the Design Workspace UI, the user carries out design tasks with the agent, and each interaction forms a record. (b) The memory system encodes each record into a unit memory (Memory Construction), clusters related memories at session end and forgets unused ones (Memory Management), and retrieves relevant memories from the next session on (Memory Retrieval). (c) In the Memory UI, the user inspects the accumulated memory and deactivates the memories they do not want kept.}
  \Description[Three-column overview of the system: workspace, memory pipeline, and memory interface]{A three-column diagram read left to right. (a) A miniature of the Design Workspace UI with an enlarged chat exchange: the user asks to make the sign-up button bigger, and the agent replies that the sign-up is now full width with a calm hero, the way the user always prefers; thin lines run from the workspace into an extract step. (b) A Memory Construction panel lists three unit memories, each pairing an episodic memory, such as asked for a bigger sign-up CTA, with a semantic one, such as wants one dominant action. An arrow leads to a Memory Management panel, where the same memories appear as diamonds inside two similarity clusters, one pair marked as belonging to the same cluster. A Memory Retrieval bar below loops back into the workspace chat. (c) A miniature Memory UI shows the accumulated memories as labeled colored clusters, with one memory shown in a card reading deactivated by the participant, its toggle switched off.}
  \label{fig:system_overview}
\end{figure*}
\section{Design of \sysname{}}
To understand what users want an agent to remember in design collaboration across sessions, we developed \sysname{} as a technology probe, an instrument well suited to eliciting empirical insights from users in real-world settings~\cite{hutchinson2003technology}. Its core function lets users inspect the memory the agent builds over sessions and intervene in it, and we kept the rest of the system to what was needed to support that function so users would attend to the memory rather than the tool itself. We situated our probe in visual interface design because such work depends on information that varies in both scope and form: enduring personal preferences, project-specific constraints~\cite{feng2023understanding}, and visual judgments that users may rarely articulate~\cite{park2024we}. These differences create consequential choices about what an agent should retain across sessions, how memories should be represented, and when users may want to revise or remove them, making it a useful setting for studying intervention in agent memory. The following sections describe the interfaces and memory architecture of \sysname{}.

\subsection{System Overview}
\sysname{} is a web application where users perform visual interface design tasks with an LLM-based agent that maintains long-term memory across sessions (Figure~\ref{fig:system_overview}). Our design goal was to let users experience how memory is formed and used in the course of real design work and to let them inspect and intervene in that memory directly. \sysname{} is therefore built around two main interfaces: the Design Workspace UI, where the design work takes place (Section~\ref{sec:design_workspace_UI}), and the Memory UI, where users can inspect the memory the agent accumulates as the collaboration proceeds and intervene in it (Section~\ref{sec:memory_UI}).

\subsubsection{System Walkthrough}
Users work with the agent across sessions, each on a different visual interface design task, called a \emph{mission} in the interface. Before a mission, they read its description and can leave a free-text pre-session note for the agent about what they want it to remember. Users then carry out the mission with the agent in the Design Workspace UI. They ask the agent to search for references, develop design ideas, and generate mockups, refine these artifacts through conversation while leaving feedback on the agent's responses, and finish by designating one mockup as the final design. The agent builds its memory from these interactions as the session proceeds, and after the mission, users review the memories formed in that session and intervene in them through the Memory UI, which they can also revisit from the lobby between sessions. The updated memory carries over into the agent's work in the next session, and as this cycle repeats, memory accumulates.

\subsection{Design Workspace User Interface}
\label{sec:design_workspace_UI}

\begin{figure*}[t]
  \centering
  \includegraphics[width=\textwidth]{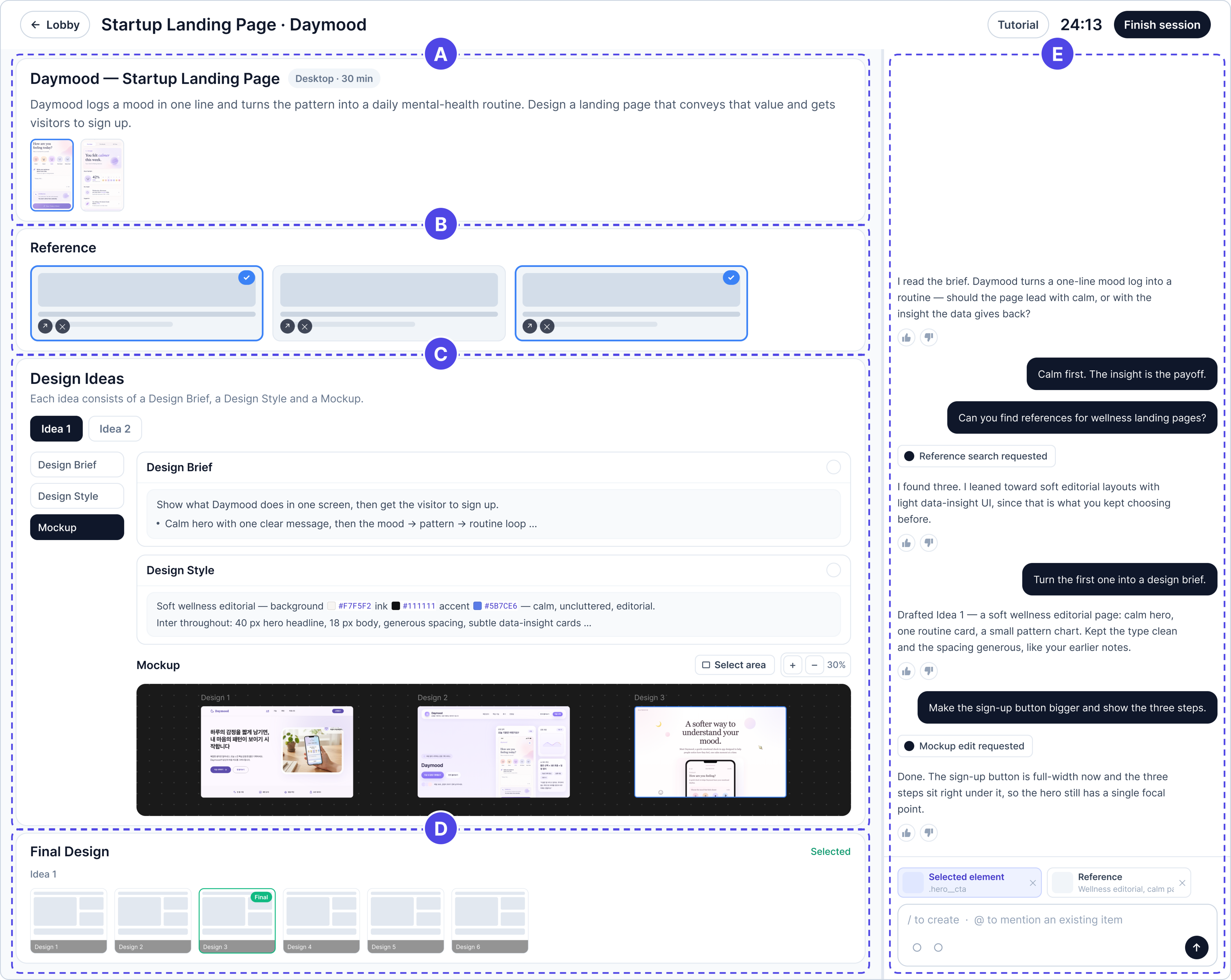}
  \caption{The Design Workspace UI of \sysname{}. The left design panel includes a mission card (A) presenting the UI design mission assigned for the session, along with three working areas for the mission. The reference area (B) keeps the references collected during the session. The design idea area (C) holds the ideas, each consisting of a design brief, a design style, and a mockup rendered as multiple candidates on a canvas. The final design area (D) lets users select one of these candidates as the session's final design. In the chat panel (E), users carry on an open-ended conversation with the agent, asking it to take on parts of the work and leaving thumbs-up or thumbs-down feedback on its responses. Requests are written in the input field, where users can also select any part of the left panel and attach it to the message so that the request refers to it directly.}
  \Description[Annotated screenshot of the Design Workspace UI during a landing-page design mission]{A design panel fills the left two thirds, stacking the mission card (A), the reference area (B) with three collected references, the design idea area (C) showing a design brief, a design style with color codes, and a canvas rendering three mockup candidates, and the final design area (D) with one of six candidates marked Final. In the chat panel (E) on the right, the user and agent discuss the mockups, each agent response carrying thumbs-up and thumbs-down buttons. The main text describes the role of each area.}
  \label{fig:design_workplace_UI}
\end{figure*}

Users carry out UI design work with the agent in the Design Workspace UI (Figure~\ref{fig:design_workplace_UI}), which consists of a design panel on the left, where the work is laid out, and a chat panel on the right, where the conversation takes place. The design panel holds, alongside the mission card for the session, a reference area, a design idea area, and a final design area. Each design idea consists of a design brief, a design style, and a mockup rendered as multiple candidates on a canvas, and users designate one of these candidates as the final outcome of the session. We designed the session to span the successive stages of a UI design task~\cite{newman2000sitemaps, herring2009getting, myers2008designers}, from reference search and ideation to mockup production, so that information worth remembering could emerge throughout the process rather than at any single stage~\cite{park2024we, peng2026designtrace}.

Through the chat panel, users can ask the agent to search for references, generate design ideas, and write or revise briefs, styles, and mockups, and can also converse with it freely. The chat panel also accepts images as input and provides two shortcuts for writing a message. A slash command (\texttt{/}) explicitly invokes a specific operation (e.g., \texttt{/add-idea}, \texttt{/generate-mockup}), and an \texttt{@} mention refers to a specific element in the design panel (e.g., \texttt{@idea1-brief}). Users can also select a specific spot in a mockup directly on the canvas and attach it to the message. Beyond making requests, they can leave a thumbs-up or thumbs-down on each of the agent's responses and provide a reason. 

However, users cannot add references or edit briefs, styles, or mockups directly, and can only delete references and design ideas. Since the probe is meant to observe what an agent should remember during design collaboration, we imposed this constraint so that users would express their design intent to the agent rather than do the work themselves.

When the design work is complete, ending the session prompts the agent to update its long-term memory from the session (Section~\ref{sec:memory_architecture}), and users move to the Memory UI to review the result (Section~\ref{sec:memory_UI}).

\subsection{Memory Architecture}
\label{sec:memory_architecture}

The agent in \sysname{} maintains a single long-term memory store that persists across sessions. We designed this memory to follow the pipeline described in prior work for long-term memory in LLM agents, namely construction, management, and retrieval, with retrieved memories then utilized in the agent's subsequent actions~\cite{wu2025human, du2026memory}. In designing each component of this memory, we drew on existing agent memory frameworks and systems~\cite{sumers2024cognitive, xu2025amem, pan2025memory}, as detailed in the following subsections.

Each piece of what users ask the agent to remember before a session, and each turn of their interaction with the agent during it, forms a \emph{record}. Records are encoded into memory one at a time. When the session ends, the new memories are committed to the store, and the store as a whole is clustered and labeled. In later sessions, the agent retrieves and uses memories relevant to the user's current request. The entire pipeline runs automatically, but users can inspect and intervene in the resulting memory through the Memory UI (Section~\ref{sec:memory_UI}).

\subsubsection{Memory Representation}
A unit memory is an individual entry in the memory store. One is created for each record, and it consists of the record itself, an episodic memory, a semantic memory, keywords, and metadata~\cite{xu2025amem}. We chose this one-to-one structure because users inspect the agent's memory to judge which memories are right and which are not, and a memory tied to a single record~\cite{park2023generative, rasmussen2025zep} can be judged against that record. Keeping the original record alongside what is extracted from it also retains details that are lost when only brief summaries are stored~\cite{wu2025longmemeval}. From each record, we extract an episodic memory, a factual account of what happened, and a semantic memory, general knowledge about the user inferred from it~\cite{sumers2024cognitive}. Each unit memory also carries a state, active or inactive, and a retention value. Only active memories are clustered and retrieved, while inactive memories remain in the store but are not used. We designed retention to rise with retrieval and fall without it, so that the agent can forget memories on its own (Section~\ref{sec:memory_management}). Users can see all of these for each unit memory in the Memory UI (Section~\ref{sec:memory_UI}).

\subsubsection{Memory Construction}
\label{sec:memory_construction}

Memory construction turns four kinds of records into unit memories of the same structure. A pre-session record is one piece of what the user wrote for the agent to remember. A conversation record is a user input and the agent's response. A feedback record is the input and response that received the vote, the thumbs-up or thumbs-down, and the reason the user wrote. An action record is a direct manipulation by the user, such as deleting a reference or designating the final design, together with a description of its target. Images in a record are converted into text descriptions, while mockup elements attached from the canvas are kept as HTML. We chose this representation to use a common text-based memory pipeline across record types and to let users inspect what was extracted from images in the Memory UI. This is consistent with language-agent architectures that translate perceptual input into textual observations~\cite{sumers2024cognitive} and with GUM, which transcribes screenshots into text before inferring propositions about the user~\cite{shaikh2025creating}. 

Once formed, each record undergoes LLM-based encoding that extracts episodic memory, semantic memory, and keywords, with the preceding context added for records formed during a session. The pre-session note, being free-form text, is first segmented into small units of information~\cite{pan2025memory}, each of which becomes a record, and the original text is retained alongside. Semantic extraction targets not the action itself but the preferences and intentions behind it, as general knowledge about the user~\cite{gao2024aligning, zhao2026behavior}.

\subsubsection{Memory Management}
\label{sec:memory_management}
Memory management maintains the store through two automatic processes, reorganization and forgetting. In a store of unit memories, each formed from a single record, information that spans several records is not contained in any one memory. Memory systems therefore commonly group related memories, whether by topical similarity~\cite{kang2025memory}, level of abstraction~\cite{sun2026hmem}, or connections among entities~\cite{rasmussen2025zep}. We adopted one such approach, clustering memories by similarity, both to aid retrieval and to let users browse the store with ease. This reorganization occurs when a session ends, recomputing the clusters from scratch across all active memories. Clusters are computed over the embeddings of unit memories, and an LLM assigns each cluster a title and a summary.

As a collaboration continues, a user's preferences may shift while memory keeps growing, leaving memories that no longer apply in the store, where they can be retrieved and reused in later work~\cite{xiong2026memory} or keep the agent fixed to earlier sessions~\cite{huang2026controllable}. Keeping such memories from accumulating is necessary, and forgetting rarely used memories has emerged as a promising approach~\cite{zhong2024memorybank, kang2025memory, zhang2025survey}. We therefore adopted retention-based forgetting, in which each memory's retention value declines over sessions and increases whenever the memory is retrieved and used in the agent's prompt~\cite{sun2026hmem}. We also let the user's reactions move it, increasing the retention of memories retrieved for a turn when the user leaves a thumbs-up on the agent's response and decreasing it on a thumbs-down. A memory whose retention value reaches zero is deactivated and excluded from retrieval and clustering. Through pilot sessions, we tuned the magnitude of these changes so that deactivation would begin around the middle of the study, allowing participants to experience forgetting within the study period and us to observe how they responded when information they needed was forgotten. A memory whose embedding is nearly identical to one already stored is also deactivated as a duplicate~\cite{chhikara2025mem0}, and users can apply or reverse the same deactivation themselves in the Memory UI.

\subsubsection{Memory Retrieval}
Memory retrieval runs whenever the user sends a message, supplying the agent with active unit memories relevant to the current request. Because it runs on every such request, candidate selection uses embedding operations alone, without any LLM call. Candidates are ranked by cosine similarity to the query~\cite{xu2025amem}, with a memory's score increased when other memories in its cluster are closer to the query, so that a memory matching the query in topic is not overlooked due to low individual similarity. The top 10 memories are then listed in the agent's prompt, each with its episodic and semantic memory, and the agent draws on them in its responses and artifacts based on their relevance to the request.

\begin{figure*}[h]
\begin{center}
    \includegraphics[width=\textwidth]{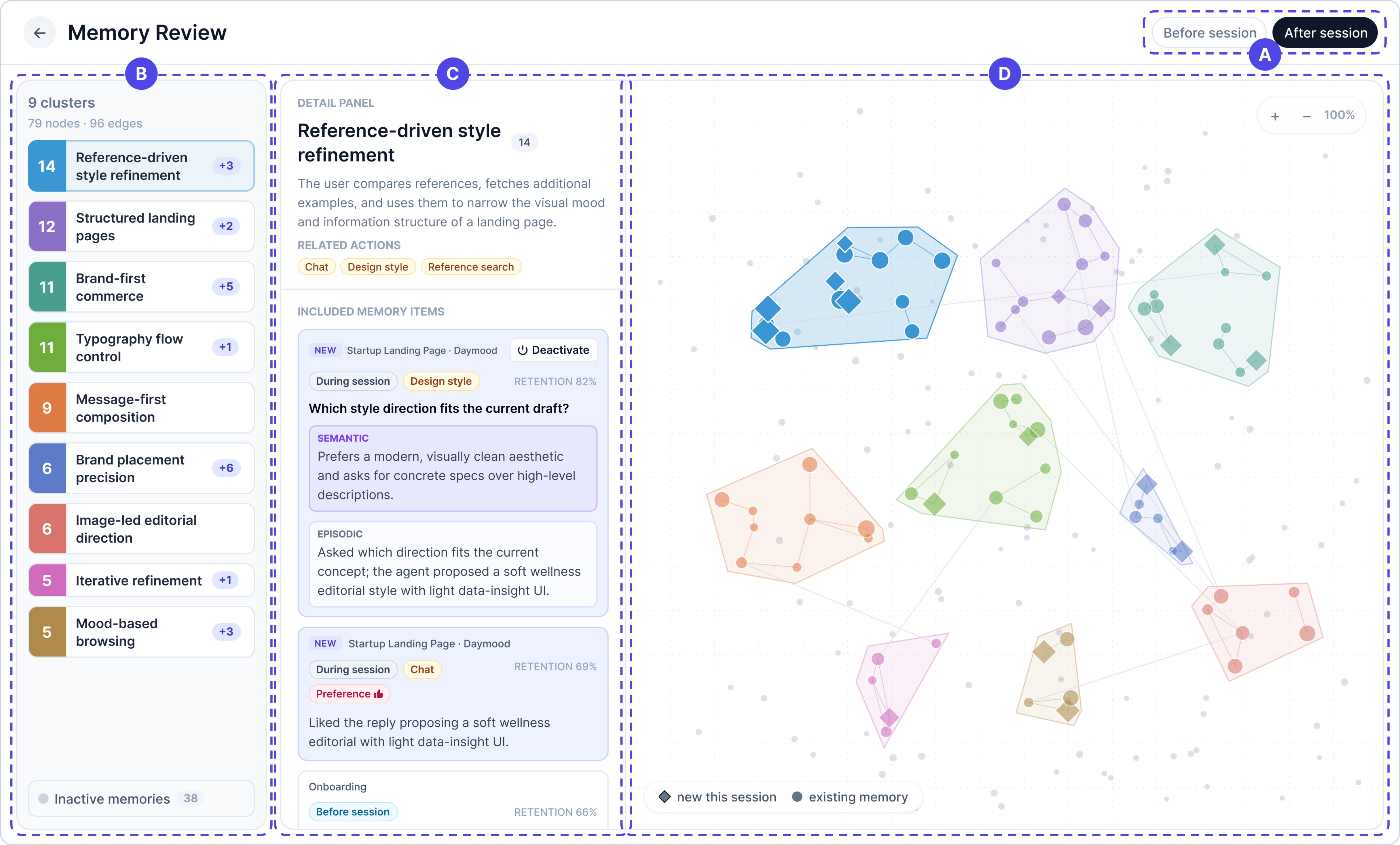}
    \caption{The Memory UI of \sysname{}. The phase toggle (A) switches the view between the memory store before and after the session. The cluster list (B) shows each cluster's title and member count, with a badge for the number of memories the session added. Deactivated memories are collected at the bottom of the list. The detail panel (C) shows the summary of the selected cluster and its unit memories, each with its record, episodic and semantic memory, and retention; the Deactivate button on a selected memory excludes it from later retrieval. The graph view (D) shows unit memories as nodes linked and clustered by embedding similarity and sized by retention; memories added during the session are drawn as diamonds, and deactivated memories appear as ungrouped gray dots.}
    \Description[Annotated screenshot of the Memory UI opened after a design session]{A header reads Memory Review, with a Before session and After session toggle (A) on its right, After session selected. Down the left, the cluster list (B) shows nine clusters with titles such as Reference-driven style refinement, each with a member count and a plus-N badge, and an Inactive memories entry at the bottom. The detail panel (C) shows the selected cluster's title, summary, related-action tags, and its memory items; the first item, a design-style record with retention 82 percent and a Deactivate button, pairs a semantic memory (prefers a modern, visually clean aesthetic) with an episodic one, and another item is tagged as a before-session record. The graph view (D) fills the right half with nine colored clusters of circle and diamond nodes joined by thin edges and small gray dots scattered outside them; a legend marks diamonds as new this session and circles as existing memories. The main text describes the role of each element.}
    \label{fig:memory_UI}
\end{center}
\end{figure*}

\subsection{Memory User Interface}
\label{sec:memory_UI}
Users inspect the agent's memory and intervene in it through the Memory UI (Figure~\ref{fig:memory_UI}). It consists of a session filter, a cluster list on the left, a detail panel, and a graph view. Selecting a cluster from the list displays its title and summary in the detail panel, along with its unit memories, where users can check each unit's record, episodic memory, semantic memory, and retention. The graph view visualizes the memory store as a whole, placing unit memories as nodes according to their positions in the embedding space and grouping them into clusters, with node size reflecting retention, so that users can see at a glance which memories are actively used and which are fading. To help users track changes as memory accumulates, the session filter narrows the view to the memories created in a chosen session, and badges on the cluster list indicate which clusters received the memories added in the most recent session.

We let users intervene in whether a memory is applied by giving them control over its active state. Users can deactivate a unit memory to exclude it from later retrieval, and reactivate a deactivated one from the list collected at the bottom of the cluster list. Since deactivated memories remain in the store, users can both revive a memory the system has forgotten and make the agent forget one it still holds.

\subsection{Implementation}
\sysname{} is a web application built with Next.js and deployed on Vercel. All interaction logs, memories, and design artifacts are stored in and served from Firestore. The chat agent runs on gpt-5.4 through the OpenAI API, and for reference search, gpt-5.4 forms the queries, and OpenAI's web search tool runs them. Since the memory pipeline operates in real time on every interaction, we use the lighter gpt-5.4-mini to encode records and generate cluster titles and summaries. Images in a record are converted to text by the same model's vision capability, and the rest of the pipeline operates on text alone. Mockups are generated and edited by calling Google Stitch through its official SDK. Embeddings are produced with text-embedding-3-large, stored as L2-normalized 3072-dimensional vectors, and similarity search runs as exhaustive cosine computation on the server. \sysname{} was implemented with the assistance of an LLM-based coding assistant.
\begin{figure*} [h]
\begin{center}
    \includegraphics[width=\textwidth]{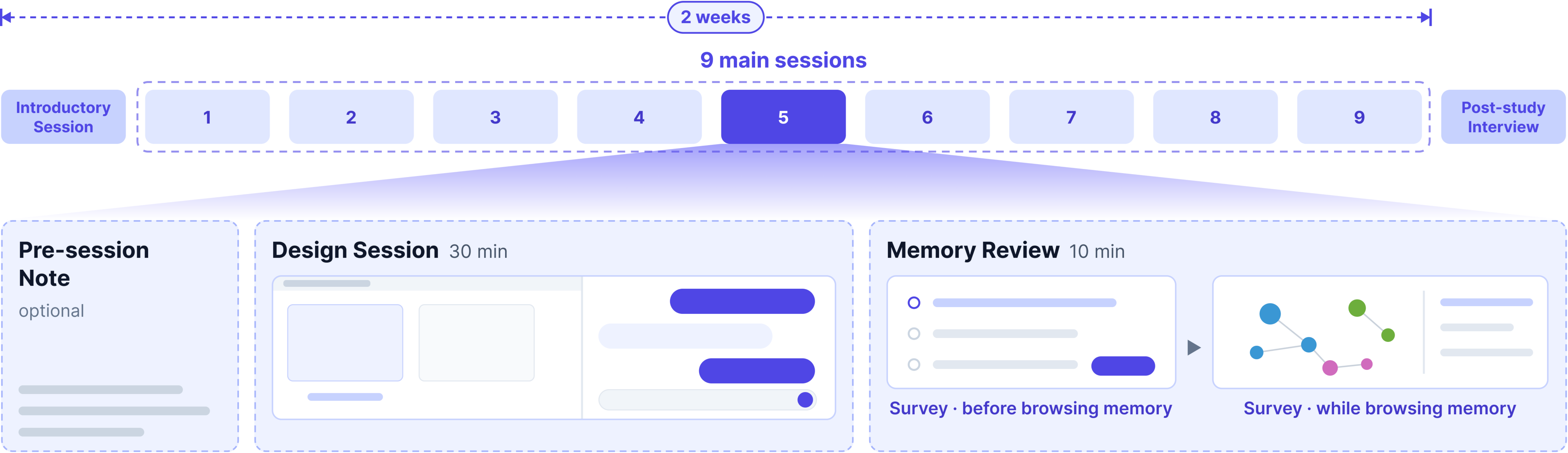}
    \caption{The study procedure. Participants completed an introductory session and nine main sessions within two weeks, followed by a post-study interview. Each main session consisted of an optional pre-session note, a 30-minute design session, and a memory review, in which participants answered a survey once before browsing the memory and once while browsing it.}
    \Description[Timeline of the study with one main session expanded]{A timeline: an Introductory Session box, nine numbered session chips under a dashed bracket labeled 2 weeks, and a Post-study Interview box outside the bracket. A wedge expands session 5 into three cards: Pre-session Note, Design Session, and Memory Review with two miniature survey panels. The main text describes the procedure.}
    \label{fig:study_procedure}
\end{center}
\end{figure*}

\section{User Study}
We conducted a user study in which participants carried out nine design sessions with \sysname{} to explore what users want the agent to remember and how they want mismatches in that memory resolved as memory accumulates. The purpose of the study was not to evaluate the usability of the system, but to use \sysname{} as a technology probe to understand what users expect of memory and how they judge it as it accumulates through their own interaction. The study addresses the following three research questions:
\begin{itemize}
    \item RQ1: What do users want an agent to remember in visual interface design collaboration across sessions?
    \item RQ2: What mismatches arise between what users want remembered and what the agent retains?
    \item RQ3: How do users intervene in the memory as it accumulates, and how do they want to resolve mismatches?
\end{itemize}

\subsection{Participants}
We recruited 20 participants who either majored in design-related fields such as visual, industrial, or interface design or currently work as interface or UI/UX designers. The participants (13 females and 7 males; $MEAN_{age}=26.1$, $SD_{age}=1.9$) had an average of 5.2 years of experience in visual interface design ($SD=2.3$ years, $MAX=10$ years, $MIN=2$ years). All participants had prior experience using LLM-based agents in their design workflows. Participants received 150,000 KRW (approximately USD 106) as compensation. The study was approved by our institution's Institutional Review Board (IRB).

\subsection{Procedure}
As shown in Figure~\ref{fig:study_procedure}, the study spanned two weeks, consisting of an introductory session, nine main sessions with \sysname{}, and a post-study interview.

\textbf{Introductory Session.}
We explained the purpose and procedure of the study and obtained written consent. We then walked participants through how the sessions proceed, what the missions are, and each feature of \sysname{}, followed by a practice session on a free-topic mission that included the memory review, just as in the main sessions. Since memories created during the practice session carried over to later sessions, participants observed the agent drawing on its memory from the first main session.

\textbf{Main Sessions.}
Starting the day after the introductory session, participants completed nine main sessions on their own, one session per day at a time of their choosing. The nine sessions were meant to take participants past the first few, in which longitudinal studies of AI tools have reported familiarization and shifting trust~\cite{long2024not, kuang2026it}, and the two-week period allowed for days when participation was difficult. In each session, participants could first write an optional pre-session note about what they wanted the agent to remember. They then worked on that session's mission with \sysname{} for 30 minutes. We assigned a different mission in each session, in a random order for each participant. The nine missions paired three common visual interface design task types (a startup landing page, a portfolio hero section, and a mobile e-commerce product listing) with three clients each (Table~\ref{tab:missions}). We varied the client within each task type to examine what the agent carried forward and whether it remained relevant to the user's work on similar tasks for other clients.

\begin{table*}[h]
  \caption{Post-session survey questions. Part 1 (session review) is
    shown immediately after each session ends; Part 2 (memory review)
    follows Part 1 and is answered while browsing the agent's memories.
    In items marked with $\dagger$, participants could refer to
    specific unit memories by mentioning them directly in the answer.
    All items were required.}
  \label{tab:survey-questions}
  \small
  \begin{tabularx}{\textwidth}{@{}p{2.1cm} c X p{3.6cm}@{}}
    \toprule
    \textbf{Phase} & \textbf{\#} & \textbf{Question} & \textbf{Response type} \\
    \midrule
    \multirow[t]{4}{=}{Part 1\newline Session review\newline
      \footnotesize(immediately after each session)}
      & Q1 & In today's session, I felt the agent understood how I work. & 7-point Likert \\
      & Q2 & In today's session, I felt the agent understood my design tastes and preferences. & 7-point Likert \\
      & Q3 & In today's session, I felt collaborating with the agent went smoothly. & 7-point Likert \\
      & Q4 & From today's session, list as many things as you can, in detail, that you want the agent to remember going forward. & Open-ended \\
    \midrule
    \multirow[t]{7}{=}{Part 2\newline Memory review\newline
      \footnotesize(after Part 1, while browsing memories)}
      & Q5 & Browse the memories and check whether the things you expected to be remembered are actually there. Which items are they? & Open-ended$^\dagger$ \\
      & Q6 & Is there any information that is wrong, unnecessary, or remembered differently from what you wanted? How should it have been stored? & Open-ended$^\dagger$ \\
      & Q7 & Is there any information you hoped would be remembered but is missing? & Open-ended$^\dagger$ \\
      & Q8 & If you said above that some memories need correction or addition, how would you like them to be fixed? Answer for each item you mentioned. & Open-ended$^\dagger$ \\
      & Q9 & Set any memories you would like to deactivate or activate. & Interactive (memory activation) \\
      & Q10 & Overall, the memories I have browsed accurately reflect me. & 7-point Likert + Open-ended \\
      & Q11 & While browsing the memories, did you discover any tastes or work habits of yours you had not noticed before? & Open-ended$^\dagger$ \\
    \bottomrule
  \end{tabularx}
\end{table*}

After each design session, participants moved on to a memory review survey (Table~\ref{tab:survey-questions}), which took about 10 minutes on average. We required this review after every session to capture mismatches between the agent's memory and participants' expectations while they still recalled the session, and to track how these mismatches changed across sessions. The review proceeded in two steps. Before browsing the memory, participants rated, in a survey, how well they felt the agent had understood their way of working and preferences during the session, and described what they wanted the agent to remember. They then inspected the memories created from the session in the Memory UI. In the survey, they identified which memories captured what they expected to be remembered and which were wrong, unnecessary, or remembered differently than they wanted, noted anything missing, and described how they wanted such mismatches resolved. Lastly, they deactivated the memories they did not want to keep, giving a reason for each.

\textbf{Post-Study Interview.}
After all sessions, we conducted 45-minute semi-structured interviews to explore participants' experiences in depth. While reviewing each participant's final memory and review responses, we asked what the agent remembered that proved valid, what diverged from their expectations, how they wanted to resolve such mismatches, and how they experienced the collaboration overall while inspecting and intervening in the memory. All interviews were audio-recorded for transcription and analysis.

\subsection{Data Analysis}
\label{sec:data_analysis}
We first computed descriptive statistics on the interaction logs and the memory store. From the logs, we summarized messages exchanged with the agent, feedback on its responses, and pre-session notes; from the memory store, we summarized unit memories by record type and cluster, and whether each remained active, was forgotten by the agent, or was deactivated by the participant. To examine changes across sessions, we fitted a linear mixed-effects model (REML) to each of the four post-session ratings, with session order as a fixed effect and by-participant random intercepts and slopes, and tested the fixed effect with Wald $z$ tests.

We then conducted a thematic analysis~\cite{braun2006using} of the memory review notes, the reasons participants gave when deactivating memories, and post-study interview transcripts. The first author, a PhD student in HCI, open-coded these, along with the interaction logs, over multiple iterations, and another author with a PhD in HCI also contributed to the coding. The research team discussed the codes and grouped them into overarching themes, finalizing a codebook for the type of information participants wanted remembered (Q4, Table~\ref{tab:memory-types}) and the type of mismatch they reported (Q6 and Q7, Table~\ref{tab:memory-mismatches}). The two authors then coded the memory review notes with this codebook until they reached agreement, assigning information types to Q5 through Q7 responses as well, and counted the participants and sessions in which each type appeared. These counts and the participant counts in the thematic findings describe how widely a finding was shared and are not used for statistical inference~\cite{maxwell2010using}.
\section{Findings}
\begin{table*}[h]
  \caption{Types of information participants wanted the agent to remember, grouped into user information, agent directives, and agent failures, with example entries from their memory reviews. P = participant, S = session. Under each category and type, P and S are the numbers of participants (of 20) and sessions (of 180) whose Q4 responses (Table~\ref{tab:survey-questions}) included it.}
  \label{tab:memory-types}
  \small
  \newcolumntype{T}{>{\raggedright\arraybackslash}p{0.14\textwidth}}
  \newcolumntype{U}{>{\raggedright\arraybackslash}p{0.24\textwidth}}
  \newcolumntype{E}{>{\raggedright\arraybackslash}p{\dimexpr0.50\textwidth-6\tabcolsep\relax}}
  \begin{tabular}{
      @{}
      >{\raggedright\arraybackslash}p{0.12\textwidth}
      p{\dimexpr0.88\textwidth-2\tabcolsep\relax}
      @{}
  }
    \toprule
    \textbf{Category} &
    \begin{tabular}{@{}TUE@{}}
        \textbf{Type} & \textbf{Description} & \textbf{Example memory review entry}
    \end{tabular} \\
    \midrule
    \begin{tabular}{@{}l@{}}
        \textbf{User} \\ \textbf{information} \\ \footnotesize (P:~16, S:~61)
    \end{tabular} &
    \begin{tabular}{@{}TUE@{}}
        User design preferences\newline\footnotesize (P:~12, S:~36) &
        The user's preferences for design outcomes, whether expressed in words or shown in action. &
        ``Remember that I prefer information shown as minimally as possible, and follow that when writing design briefs.'' (P3, S2) \newline
        ``I do not prefer serif type in most design cases, so I would rather it not be used.'' (P16, S2) \\
        \cmidrule{1-3}
        User work practices\newline\footnotesize (P:~11, S:~23) &
        Habitual ways in which the user proceeds through design work. &
        ``I like to work by changing one thing at a time, revising one element after another.'' (P17, S1) \newline
        ``Once a mockup exists, I quickly generate several alternatives and compare them to decide the final one.'' (P6, S8) \\
        \cmidrule{1-3}
        User vocabulary\newline\footnotesize (P:~6, S:~15) &
        What the user means by the terms they use to describe designs. &
        ``The line spacing I want, and roughly what 120\%, 140\%, and 160\% line spacing mean.'' (P10, S7) \newline
        ``I want it to know the difference between `generate an image yourself,' `search for an image,' and `use the image I provided.'\,'' (P20, S7)
    \end{tabular} \\
    \midrule
    \begin{tabular}{@{}l@{}}
        \textbf{Agent} \\ \textbf{directives} \\ \footnotesize (P:~19, S:~108)
    \end{tabular} &
    \begin{tabular}{@{}TUE@{}}
        Design directives\newline\footnotesize (P:~16, S:~58) &
        Rules that the design output must follow. &
        ``Hero section titles should run to at most two lines, with at most one line break.'' (P19, S8) \newline
        ``No mindless overuse of sans serif. Pick the typeface to fit the situation.'' (P8, S5) \\
        \cmidrule{1-3}
        Collaboration directives\newline\footnotesize (P:~14, S:~52) &
        Rules on how the agent should proceed through the work, rather than on what the output should be. &
        ``Keep to the order of new draft, brief, style, reference research, brief revision, style revision, then mockup.'' (P9, S4) \newline
        ``When you fetch three references, do not bring overlapping ones. Bring three that differ.'' (P5, S9) \\
        \cmidrule{1-3}
        Communication directives\newline\footnotesize (P:~12, S:~31) &
        Rules on how the agent should respond and communicate with the user. &
        ``When you bring a reference, tell me specifically which part of that website matched my instruction and why you chose it.'' (P5, S7) \newline
        ``No need to explain at length why you designed it that way. I would rather you kept it dry, like `Here is the design.'\,'' (P18, S1)
    \end{tabular} \\
    \midrule
    \begin{tabular}{@{}l@{}}
        \textbf{Agent} \\ \textbf{failures} \\ \footnotesize (P:~19, S:~61)
    \end{tabular} &
    \begin{tabular}{@{}TUE@{}}
        &
        Incidents in which the agent acted against the user's instructions, which the user wanted remembered so that they would not recur. &
        ``It generates images on its own instead of using the one I provided. I hope this gets fixed.'' (P20, S6) \newline
        ``I asked for the same thing over and over. I want it to remember why I kept asking, and to stop returning the same disappointing result.'' (P12, S9)
    \end{tabular} \\
    \bottomrule
  \end{tabular}
\end{table*}
We first present descriptive statistics of the sessions and the memory the agent accumulated, then report what participants wanted the agent to remember (RQ1), the mismatches between that and what the agent retained (RQ2), and how participants intervened in the memory and wanted those mismatches resolved (RQ3).

\subsection{Descriptive Statistics}
\label{sec:descriptive_statistics}
The 20 participants completed the nine sessions over an average of 11.1 days, generated 467 mockups in total ($M = 2.59$ per session, $SD = 1.60$), and designated one as the final design for each session (examples in Appendix~\ref{app:mission}). Participants sent the agent 3,452 messages over the study, or 19.2 per session ($SD = 6.0$).

The agent stored 4,403 unit memories over the study (220.2 per participant by the end; $SD = 47.3$) and 24.5 per session ($SD = 8.0$). Most came from conversation records (3,392, 77.0\%). Action records, in which participants deleted a reference or a design idea or designated the final design, accounted for 399 (9.1\%), feedback records for 370 (8.4\%), and pre-session records for 242 (5.5\%). At the end of the study, 2,270 of these memories (51.6\%) were active. Of the remainder, the agent had forgotten 1,879 (42.7\%) on its own (Section~\ref{sec:memory_management}), participants had deactivated 197 (4.5\%) themselves, and 57 (1.3\%) had been deactivated as duplicates. Table~\ref{tab:memory_states_by_message} breaks these outcomes down by record type. We clustered the active memories after each session and showed them to participants in this form. By the end of the study, each participant's store held an average of 15.6 clusters ($SD = 1.1$), each with 7.3 memories ($SD = 5.1$).

Averaged across sessions, participants rated memory accuracy highest ($M = 5.07$), the agent's understanding of how they work ($M = 4.68$) and of their design preferences ($M = 4.69$) below it, and ease of collaboration lowest ($M = 4.07$). All four ratings rose over the nine sessions, the three collaboration ratings by 0.19 to 0.25 points per session and the accuracy rating by 0.09, with confidence intervals excluding zero in every case (Table~\ref{tab:ratings}).

\subsection{RQ1: What Users Want the Agent to Remember}
\label{sec:findings-rq1}
\begin{table*}[t]
    \caption{Types of memory mismatches reported in participants'
    post-session reviews, grouped into incorrect, unnecessary,
    and missing memories. P and S are the numbers of participants (of 20)
    and sessions (of 180) whose Q6 or Q7 responses
    (Table~\ref{tab:survey-questions}) included each type or subtype.}
    \label{tab:memory-mismatches}
    \centering
    \small
    \renewcommand{\arraystretch}{1.12}
    \setlength{\tabcolsep}{6pt}
    \newcolumntype{Y}{>{\raggedright\arraybackslash}p{0.25\linewidth}}
    \newcolumntype{Z}{>{\raggedright\arraybackslash}p{\dimexpr0.75\linewidth-2\tabcolsep\relax}}
    \begin{tabular}{
        @{}
        >{\raggedright\arraybackslash}p{0.12\linewidth}
        p{\dimexpr0.88\linewidth-2\tabcolsep\relax}
        @{}
    }
        \toprule
        \textbf{Type} &
        \begin{tabular}{@{}YZ@{}}
            \textbf{Subtype} & \textbf{Description}
        \end{tabular} \\
        \midrule
        \begin{tabular}{@{}l@{}}
            \textbf{Incorrect} \\ \textbf{memories} \\ \footnotesize (P:~19, S:~83)
        \end{tabular} &
        \begin{tabular}{@{}YZ@{}}
            Misinterpreted intent or behavior patterns\newline\footnotesize (P:~16, S:~58) &
            The agent misreads the intent behind task-driven choices
            or reactions, or generalizes repeated actions and trial
            and error into preferences or work practices the user
            does not endorse. \\
            \cmidrule{1-2}
            Misunderstood user vocabulary\newline\footnotesize (P:~5, S:~9) &
            The agent misunderstands the user's vocabulary, so the
            stored memory reflects a meaning the user did not intend. \\
            \cmidrule{1-2}
            Mismatched grouping\newline\footnotesize (P:~6, S:~17) &
            The grouping, hierarchy, or labeling of memories does
            not match how the user understands their relationships.
        \end{tabular} \\
        \midrule
        \begin{tabular}{@{}l@{}}
            \textbf{Unnecessary} \\ \textbf{memories} \\ \footnotesize (P:~18, S:~59)
        \end{tabular} &
        \begin{tabular}{@{}YZ@{}}
            Low-priority information\newline\footnotesize (P:~17, S:~33) &
            Minor operations, temporary fixes, or incidental details
            that the user does not consider worth retaining. \\
            \cmidrule{1-2}
            Condition-specific information\newline\footnotesize (P:~10, S:~24) &
            Information that applies only under a specific
            condition, such as the current mission or project, and
            that the user does not want carried forward to later
            work. \\
            \cmidrule{1-2}
            Unwanted repetition\newline\footnotesize (P:~2, S:~3) &
            Repeated or similar memories that the user considers
            unnecessary, including those they worry may give a
            preference undue weight.
        \end{tabular} \\
        \midrule
        \begin{tabular}{@{}l@{}}
            \textbf{Missing} \\ \textbf{memories} \\ \footnotesize (P:~19, S:~62)
        \end{tabular} &
        \begin{tabular}{@{}YZ@{}}
            Lost specifics\newline\footnotesize (P:~16, S:~36) &
            Specific information conveyed in the interaction, such as
            keywords, rules, numerical values, or visual details, is
            missing or reduced to a general description. \\
            \cmidrule{1-2}
            Uncaptured information\newline\footnotesize (P:~9, S:~14) &
            Information the user wanted remembered but left
            unexpressed or could not adequately convey in words. \\
            \cmidrule{1-2}
            Stored but forgotten or overlooked\newline\footnotesize (P:~9, S:~14) &
            Memories that were stored but later deactivated by the
            system's forgetting mechanism, or remained active but were
            overlooked by participants during review.
        \end{tabular} \\
        \bottomrule
    \end{tabular}%
    
\end{table*}
\subsubsection{Types of Information Participants Wanted the Agent to Remember}

Participants wanted the agent to remember seven types of information (Table~\ref{tab:memory-types}). User information described their preferences, how they worked, and what their terms meant. User vocabulary was not a preference to satisfy but what the agent needed to read their requests and the other memories correctly. Agent directives set rules for the output, the process, and the agent's communication. For example, participants directed the agent to remove what they saw as an AI look, such as decorative text and card boxes, from generated results. Participants also wanted agent failures remembered so that the agent would know why a request had been repeated and would not return the same result.

\subsubsection{Properties of Memories: Conditions and Priorities}
\label{sec:findings-rq1-2}
What mattered to all participants was not only what the agent remembered but also when and how that memory was applied. The condition for when a memory should apply was sometimes a property of the project, as in ``If the app is in English, I would like the site built in English as well'' (P19) or P10's preference for serif type except when working on a fashion brand, and sometimes the situation on the screen or in the task, as in ``Where text and images overlap, I would like strong color contrast so that the text stays legible'' (P5). Accordingly, P6 asked that the preference be stated together with its condition, remembered not as the intended color mood alone but as ``prefers finding references that match the color mood of the project's content.'' 

Beyond when a memory applied, most participants (19/20) did not want everything they said to be given the same weight, and wanted its importance and priority remembered as well. All participants wanted prohibitions and past failures treated as the highest priority so they would not recur. P8 requested in a memory review that ``no decorative text,'' ``absolutely no card designs that give a div a background color,'' and ``no mindless overuse of sans serif (pick the typeface to fit the situation!)'' always be observed. More generally, participants expected the agent to recognize priorities among directives, with P10 and others wanting it to distinguish what they considered important from what they considered less so. To signal this, P8 varied the emphasis in their wording, while P19 directed the agent to treat memories that appeared more often or carried more weight as higher priority.

\subsection{RQ2: Mismatches Between What Users Want Remembered and What the Agent Retains}
\label{sec:findings-rq2}

\begin{figure}[h]
  \centering
  \includegraphics[width=0.48\textwidth]{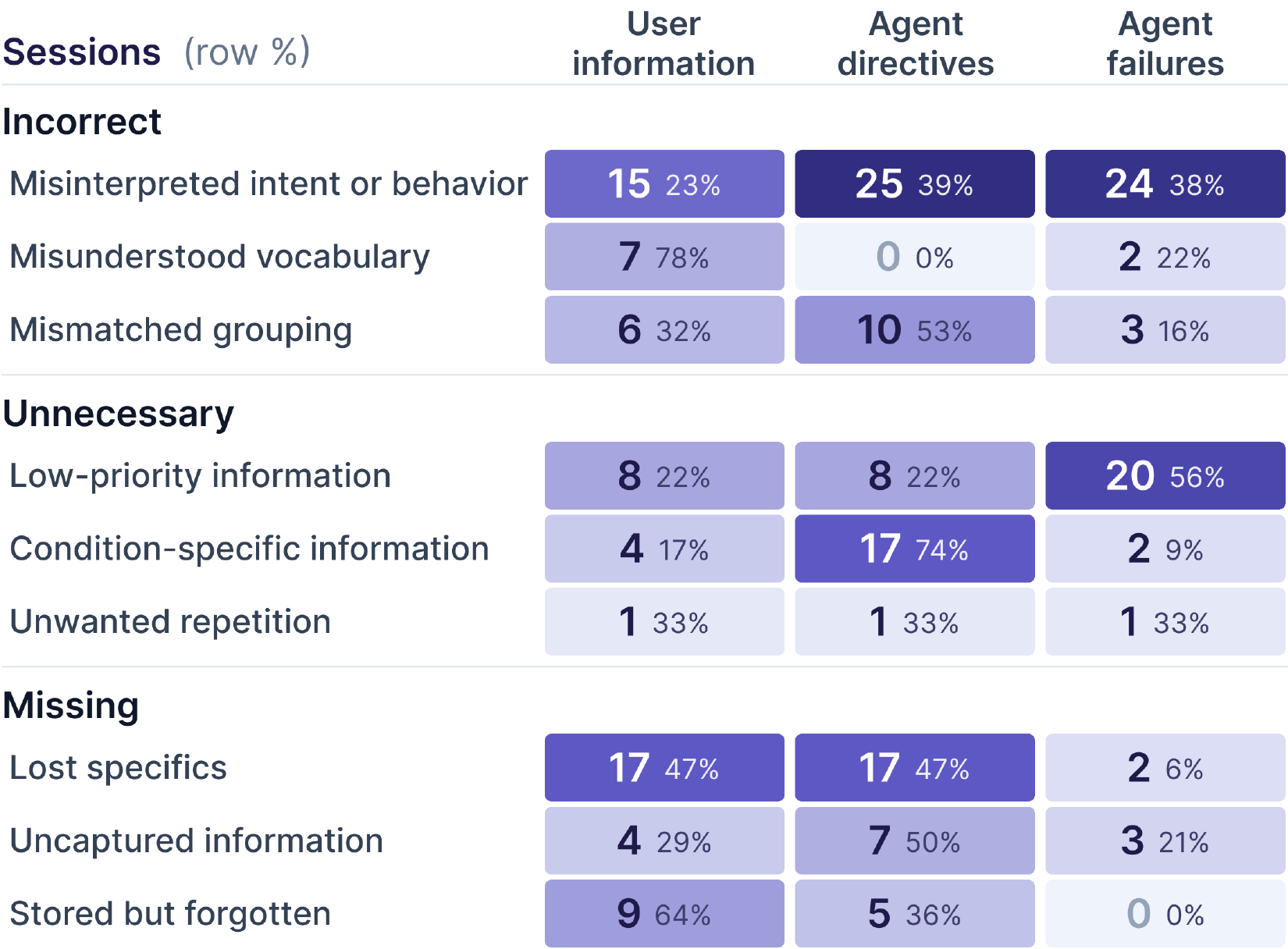}
  \caption{Cross-tabulation of mismatch types and information categories. Each cell shows the number of sessions in which participants reported that mismatch about that category of information, and the percentage within each row.}
  \Description[Heatmap of the information categories involved in each mismatch subtype]{Heatmap with one row for each of the nine mismatch subtypes, grouped under incorrect, unnecessary, and missing memories, and one column each for user information, agent directives, and agent failures. Each cell gives the number of sessions and its share within the row. Incorrect: misinterpreted intent or behavior patterns 15, 25, and 24; misunderstood user vocabulary 7, 0, and 2; mismatched grouping 6, 10, and 3. Unnecessary: low-priority information 8, 8, and 20; condition-specific information 4, 17, and 2; unwanted repetition 1, 1, and 1. Missing: lost specifics 17, 17, and 2; uncaptured information 4, 7, and 3; stored but forgotten or overlooked 9, 5, and 0.}  
  \label{fig:mismatch-summary}
\end{figure}

In this section, we report the memories participants found incorrect or unnecessary and what they found missing from memory, as summarized in Table~\ref{tab:memory-mismatches} and Figure~\ref{fig:mismatch-summary}.

\subsubsection{Incorrect Memories}
\label{sec:findings-rq2-1}
\paragraph{Misinterpreted intent or behavior patterns}
Most participants (16/20) reported misinferences of their intent, including \sysname{} storing task-specific instructions and corrective requests as personal preferences or work practices. P2 explained that a style requested for a premium wellness brand did not reflect their own preference for a hand-drawn style. Likewise, P1 changed elements one at a time because the agent had not understood their instruction, yet this was remembered as a tendency to make localized visual changes. Some participants (8/20) also reported that \sysname{} had generalized requests they repeated into a standing preference. P5 wrote of a cluster on density and spacing, ``I do not always want dense designs, but if memories like this pile up, I think it will keep making only dense designs.''

\paragraph{Misunderstood user vocabulary}
A few participants (5/20) also reported that misunderstandings of their vocabulary shaped what the agent remembered about them. P4 used ``next'' to mean ``to the right'' rather than ``below,'' yet the semantic memory represented their clarification as a preference for precise layout refinements without retaining the intended meaning. P7 similarly explained that ``reflecting'' the colors of the content images meant choosing colors that ``go well'' with them, including complementary colors, whereas the agent interpreted this as using only ``similar'' colors.

\paragraph{Mismatched grouping}
Some participants (6/20) separated memories by the level of a request and by the purpose behind repeated requests, whereas \sysname{} clustered memories by the similarity of their embeddings, which cut across these distinctions (Section~\ref{sec:memory_management}). P9, whose requests to see a finished result before discussing it had been grouped into a cluster titled \textit{Workflow Discipline}, noted that its summary described keeping to an agreed sequence, when the point of those requests was to communicate based on the final result. P10 pointed out that many of the detailed requests in one cluster belonged in the clusters on layout corrections and typographic adjustments.

\subsubsection{Unnecessary Memories}
\label{sec:findings-rq2-2}
Most participants (18/20) did not want the agent to keep some memories, even ones that were true of them, because they expected these memories to be applied out of context and to hinder rather than help the work. Judged by the conditions and priorities they wanted remembered (Section~\ref{sec:findings-rq1-2}), such a memory was low in priority, applicable only within the current project, or an unwanted repetition. What participants considered low priority included trivial memories, as well as trial-and-error and minor exchanges, which they feared would distort the agent's picture of their preferences and work. P19 wrote, ``Where I corrected something that had been made wrong, I would like it to remember only the correct version,'' and P6 said, ``What I would most like it not to remember is the commands I gave when fixing detailed elements.'' Participants expected the agent to tell project-specific requests, most of which were agent directives (Figure~\ref{fig:mismatch-summary}), from those that applied across projects, as P17 did by marking a memory as holding for this project only. P8 and P14 did not want similar memories to pile up, and P14 wrote, ``I deactivated the items stored in duplicate because they might make a memory that is not important to me seem overly important.'' P19, by contrast, had asked that memories appearing more often be treated as higher in priority, so frequency did not mean the same thing to all participants.

\subsubsection{Missing Memories}
\label{sec:findings-rq2-3}
\paragraph{Kept the tendency but lost the specifics}
Participants (16/20) found that the specifics they wanted to keep did not survive being rewritten into memory. Each unit memory keeps its record, but the semantic memory \sysname{} extracts from it is a short characterization of the user (Section~\ref{sec:memory_construction}), which drops the particulars. P16 pointed to a memory that described a preference for refinements that ``simplify typography'' and wrote, ``I would like serif typefaces not to be used.'' Of another memory, P16 wrote, ``I would like the font size not to be large, but it does not seem to remember this.'' Some participants (P3, P4, P7) pointed out that information they had conveyed through images, which \sysname{} converts into text descriptions, remained only as a few words describing a mood, and that color combinations and the proportion of white space were missing.

\paragraph{Uncaptured information}
Some participants (9/20) reported that information they wanted remembered had never been captured. It was usually an image in their heads, which neither their words nor the few actions the interface records conveyed well. P13 noted, ``It is always visual in my head, and trying to express that in text every time has its limits.'' Participants also reported that information they had left unexpressed was missing from memory. They stopped commenting when a result met their expectations, as P4 explained, ``If it just generates it well the first time, I would not ask it to revise.'' Some participants (8/20) also stopped asking after judging that the agent could not manage a request, as P7 did after repeatedly asking it to remove block-shaped elements. What remained unexpressed in either case was whether participants were satisfied or had given up on an unmet request, so silence did not necessarily indicate satisfaction.

\paragraph{Stored but forgotten or overlooked}
Some of what participants (9/20) reported as not remembered had been stored and, in some cases, since forgotten by \sysname{} (Section~\ref{sec:memory_management}), which participants noticed only at the memory review. P13, for example, recalled typography-related memories from earlier sessions that could no longer be found, and the logs we examined in the post-study interview confirmed that they had been stored and then deactivated by forgetting. In the post-study interview, P1 also noticed that even an important prohibition, not to vary the background color, had been forgotten by the end of the study, and explained, ``I asked from the start for every section to have the same background color, so there was no need for it to keep coming up, and I think its weight went to 0 and it disappeared.'' Other participants (P6, P8, P10, P15, P20) marked memories as not remembered in their memory reviews when the memories were in fact stored and active, as the list had grown long and they looked only at the most recently created ones.

\subsection{RQ3: How Users Want Mismatches Resolved as Memory Accumulates}
\label{sec:findings-rq3}

\subsubsection{How Participants Intervened in the Agent's Memory}
\begin{figure}[h]
  \centering
  \includegraphics[width=0.46\textwidth]{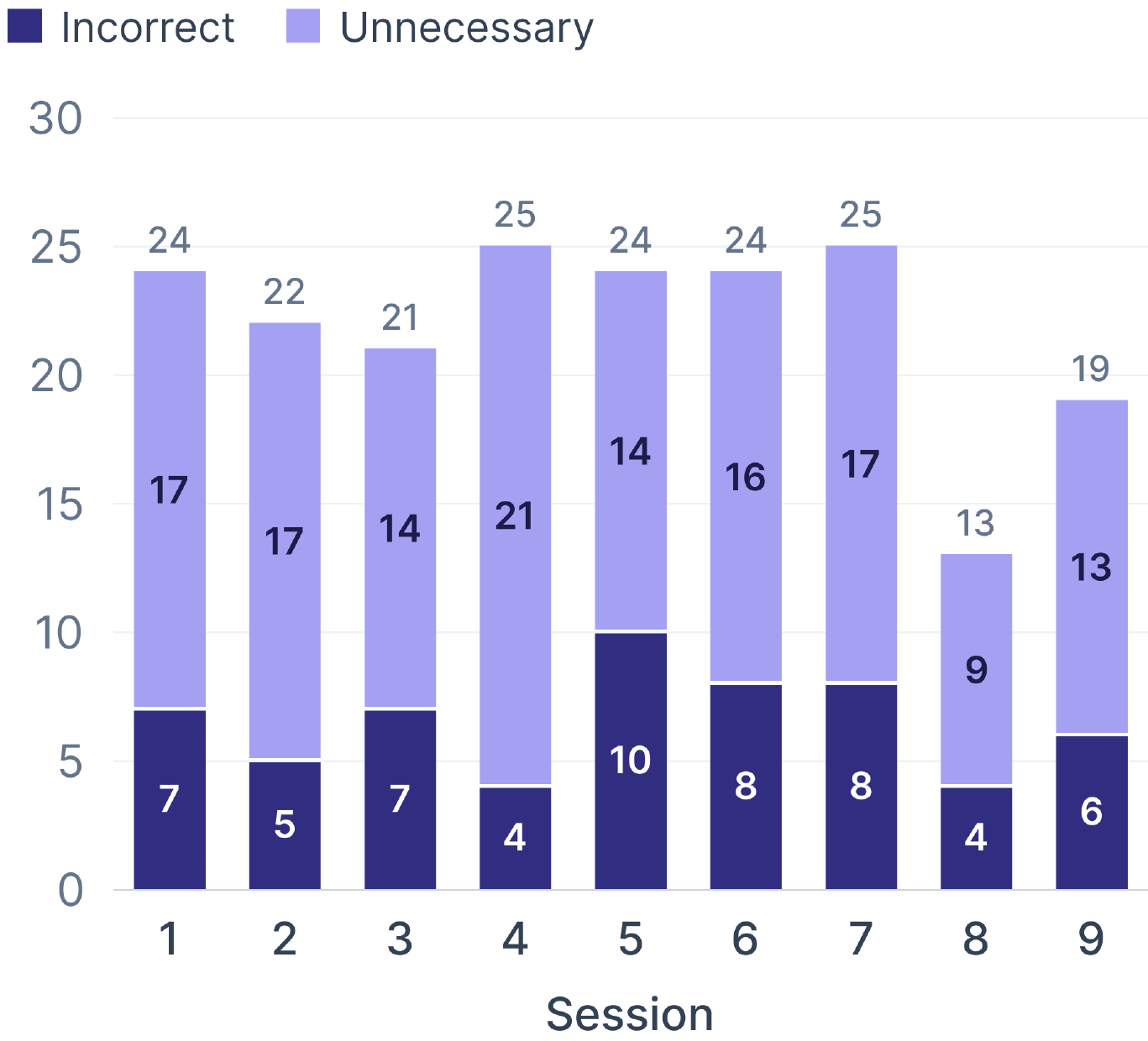}
  \caption{Memories deactivated by participants in each session. Each bar shows the number of memories participants deactivated in that session's memory review, by the reason they gave ($N = 197$).}
  \Description[Stacked bar chart of deactivated memories per session, split into incorrect and unnecessary]{Stacked bar chart with one bar for each of the nine sessions, showing the number of memories participants deactivated in that session's memory review, divided into incorrect and unnecessary. Incorrect: 7, 5, 7, 4, 10, 8, 8, 4, and 6. Unnecessary: 17, 17, 14, 21, 14, 16, 17, 9, and 13. Totals per session: 24, 22, 21, 25, 24, 24, 25, 13, and 19.}
  \label{fig:deactivation-by-session}
\end{figure}

\paragraph{Deactivating and Reactivating Memories in the Review}
Participants deactivated 197 memories in the memory reviews (Figure~\ref{fig:deactivation-by-session}), describing 138 as unnecessary and 59 as incorrect. Participants could deactivate individual memories but not clusters. Of the deactivated memories listed below the clusters, participants reactivated three, each of which \sysname{} had deactivated as a duplicate, and none of those it had forgotten. Participants found the list of inactive memories, most of them forgotten, a burden to check as it grew. P5 looked at it only now and then because ``there were so many deactivated memories,'' and P10 said that going through them one by one to bring them back ``doesn't really make sense.''

\paragraph{Addressing Missing Memories before and during the Work}
Participants also intervened outside the memory review.  After seeing what the agent remembered in each review and how it remembered it, they changed their actions in later sessions to shape what would enter memory. Most participants (17/20) wrote a pre-session note, before 97 of the 180 sessions, to record information that was difficult to introduce during a session. P20, for example, later used it to define personal terminology: ``provided image'' referred to the task image, whereas ``image in the chat'' referred to an uploaded image. Many participants (14/20) also phrased requests during a session with memory in mind. P4 noted, ``I usually write prompts really roughly. Looking at my prompts stored in memory, sometimes I could not tell what I had meant, so I started writing in more detail so that it would be stored properly.''

\subsubsection{Difficulties in Intervening in the Agent's Memory}
\label{sec:findings-rq3-difficulties}
\paragraph{Limited Operations for Addressing Mismatches}
\sysname{} let participants activate or deactivate a memory only as a whole (Section~\ref{sec:memory_UI}), and most participants (17/20) wanted operations other than these. P9 wrote that ``on/off alone is not enough.'' A memory that was right in part could only be kept or deactivated whole. P2 wrote, ``There are memories where I agree with part of the content but not with another part,'' and P4 said, ``Rather than getting rid of it altogether, just fixing the context a little [\ldots] I think revising a little would be better than deactivating.'' Nor could participants rename a cluster, merge clusters, or move a memory between them, leaving no direct way to address the grouping mismatches they reported.

\paragraph{Deciding Whether to Keep a Memory}
Some participants (5/20) also left a memory in place when they were unsure whether it would be needed or wary of losing something for nothing. P3 explained, ``Thinking about whether this was needed or not, I ended up leaving most of it as it was,'' while P13 saw no need to deactivate anything as long as the agent's work went well enough. As memory accumulated, inspecting it also became a burden, as most (14/20) found it too much to go through everything, and half (10/20) came to inspect only what a session had changed, skimming cluster titles and opening the details only when a phrase stood out (P9, P16).

\sysname{} showed participants what had been stored and each memory's retention value, but not which memories entered later responses or how they shaped the output (Section~\ref{sec:memory_UI}). Participants therefore found it hard to judge the effect of individual memories on the agent's work. P14 liked the results more as the study went on but could not tell whether the agent had improved or their memory was being applied well, and when a failure they had asked the agent to remember recurred, P15 and P19 could not tell whether it had not been stored, had been stored but not drawn on, or was a request the agent could not manage regardless. This uncertainty carried into decisions about whether to keep or deactivate a memory. P12 found it hard to say what they wanted remembered, ``because I do not know how this memory leads to behavior,'' and P2 wrote, ``I am curious what difference this memory would make to the mockups. If I asked the AI and there was little difference, I think I would deactivate it.'' Without seeing how a memory entered the work, participants could not tell whether a mismatch mattered.

\paragraph{Preferences Discovered, Unsettled, and Changed as Memory Accumulated}
Judging whether a memory was right also required participants to know their own preferences, which some had not yet recognized, were still unsure of, or found had changed. Some participants (6/20) did not know at the outset which of their preferences and work practices they wanted the agent to remember, and P20 left the pre-session note empty in the first two sessions because ``I did not know myself what I wanted it to remember.'' Seeing the memory accumulated from their interaction led many participants (16/20) to discover some of their preferences. P8 first realized on seeing a typography cluster that ``I clearly care a lot about typefaces,'' and P12 came to see repeated requests for clean design, which they had first attributed to one service's requirements, as their own preference. However, seeing memory did not settle preferences at once. P14 was uncomfortable with the agent recording a definite preference while they were unsure what style they preferred, and P4 wanted the uncertainty itself remembered, writing that ``it should be stored that I am still unsure whether I like this direction.'' Participants also knew preferences could change (6/20), as P7 found when rounding and bold, large type stopped appealing over the sessions, and P14 wanted what they came to dislike during a session either not stored or stored as a dislike. Deciding what to store thus involved judging not only what a preference was, but how sure they were of it and whether it still held.

\subsubsection{How Participants Wanted Mismatches Resolved}
\label{sec:findings-rq3-2}

\paragraph{Intervening in Memory during the Work}
\label{sec:intervening_in_flow}
Some participants (9/20) questioned the need for a memory review after every session. Rather than a separate review, many participants (13/20) wanted to intervene within the workflow. By the time of the review, they had to find the memory in question and recall why they had made the request, whereas they wanted to correct it during the work, at the moment the agent's response or output did not match what they expected. P15 wanted the memory updated ``by checking the moments during the task when mockup generation or implementation doesn't go the way I want,'' and to inspect the memories linked to that result at the same time. P9 wanted to tell the agent in conversation to correct what felt misremembered. Others wanted to decide what to remember during the conversation. P3 asked to mark in the chat what should not be remembered, and P17 proposed that the agent, while carrying out a request, ask them to confirm its inference of why they had made it.

\paragraph{Operations Beyond Activating and Deactivating}
Beyond activating or deactivating a whole memory (Section~\ref{sec:findings-rq3-difficulties}), participants wanted to change its wording, specify when it applied, reorganize related memories, and influence how the agent constructed and forgot them. Where part of a memory's wording overstated or misrepresented them, participants (7/20) wanted to edit it at the level of a sentence or a word, as when P5 felt an expression described them ``a little too strongly.'' For information that concerned only the current project, participants (P6, P7, P17) wanted to attach the condition under which it applied. P20 wanted to move memories between clusters themselves, and P2 proposed connecting two clusters on the screen to combine them. So that requests they repeated to fix an error would not be inferred as a preference, P3 wrote, ``It would be nice if I could specify that my comment is a request to fix an error,'' and P19 proposed a button for marking that the agent had not followed an instruction. Regarding forgetting, some participants (6/20) wanted to be asked before a memory was deactivated, to pin particular memories so they would not be forgotten, or to adjust the retention value themselves, while P19 wanted the agent to forget an earlier request that no longer reflected their preference. Finer-grained operations were not always preferred, however. P9 preferred correcting summaries to activating or deactivating each individual action, and P11 wrote, ``It might be easier to just delete it than to edit it.''

\paragraph{Delegating Correction to the Agent}
Most participants (16/20) wanted the agent to take on some or all of the inspection and correction, and half of all participants (10/20) wanted to hand it over entirely, since looking through the memory, making sense of it, and correcting it took more effort than they had expected. P5 explained, ``I don't think it's great if the memory only works when a person intervenes. Being able to intervene when needed seems about right.'' Others hoped the agent would keep correcting its memory on its own before they had to point out an error. P5, described in a memory as exacting after telling the agent to redo an edit that had changed nothing, wanted the agent to compare the outcome before and after carrying out an instruction and, if nothing had changed, to recognize the error and try again.

Some participants (8/20) wanted this automation but also wanted to be told what had changed and asked to confirm it. Even P12 added a condition, ``Please, absolutely automate it [\ldots] but I think it should tell me what was corrected in a summary that is easy to follow, `in Korean,' and get my confirmation.'' Others wanted a say before a memory was stored or changed, asking that the agent confirm a memory was right before storing it (P4, P17) or explain its plan in words before deleting or editing anything (P16). Confirmation, however, was not meant to require participants to inspect the agent's memory themselves each time. P17, while proposing to be asked every time, also noted the trade-off that ``it probably couldn't store as many memories as it does now.''
\section{Discussion}
In this section, we build on our findings and discuss how to address mismatches between what an agent remembers and what users want remembered. We first examine how systems can help users judge a memory by showing how it shapes the agent's work. We then propose how systems can organize memory around what is applied together. We also suggest how users can intervene without bearing the full burden of inspection. Lastly, we discuss the limitations of our probe and study.

\subsection{Surfacing How Memory Shapes the Work}
Prior work on agent memory has primarily focused on constructing accurate memories and retrieving relevant ones~\cite{shaikh2025creating,chhikara2025mem0,wu2025longmemeval}. Our findings show that accurate memory alone does not ensure it is applied as the user intended and thereby serves the collaboration in later work. Participants worried that even an accurate memory could hinder later work, as a request made for one task might keep being applied and narrow the designs the agent proposed, or similar memories might accumulate and give one preference undue weight. Conversely, some participants saw no need to correct a memory that departed from what they expected as long as the task at hand went well. Although \sysname{} exposed stored memories and their retention values, it did not show which memories entered a request or how they shaped the resulting response or artifact. When a failure they had pointed out recurred, participants could not tell whether the memory had not been stored, had not been drawn on, or made no difference, so they lacked evidence to decide whether a memory should remain, be corrected, or have its scope limited.

Assessments of a memory's value at storage may need to be revisited in light of its later use. Retention-based forgetting, as in \sysname{}, already adjusts which memories remain by lowering the retention value of those that go unretrieved~\cite{zhong2024memorybank,sun2026hmem}. Yet these signals do not necessarily reflect what users value. In our study, a prohibition a participant stated once and that the agent kept thereafter gave the participant no occasion to repeat it, so later requests seldom matched it closely enough to be retrieved, and it was forgotten by the end of the study although it still held. Memories of this kind were thus vulnerable to forgetting despite their importance, and participants noticed such losses only at the memory review. This mismatch suggests that automatic retention criteria should be complemented by opportunities for users to inspect how memories were used and, when needed, reassess whether they remain worth keeping.

Following these observations, we suggest exploring approaches that make memory use, not just its storage, visible to users, so that they have a basis for these judgments. For each response, systems could show which memories entered the prompt with a concise rationale for their use~\cite{pareek2026sensemaking}, keeping these retrieval records apart from the agent's own explanation, which may not faithfully describe what occurred~\cite{raymond2024in}. Where a memory's effect remains uncertain, users could compare outputs generated with and without it while holding everything else constant, as in comparisons of prompt variants~\cite{kim2024evallm}, with the caveat that variation between generations makes such evidence suggestive rather than conclusive. In the store, each memory could link to its uses across tasks, and retrieval frequency could be shown separately from the priority the user assigned, so important memories left unretrieved stand out.

\subsection{Shifting the Unit of Memory toward What Is Applied}

Our findings show that participants judged a memory not only by its accuracy but also by whether it would help their later work. Participants gave low priority to a memory that carried nothing later work would need, even when it was true of them. For agent directives, what mattered was the condition under which a directive held, and the memories participants found unnecessary because they held only under a specific condition were most often directives. \sysname{} constructed a memory from each interaction as it occurred rather than from what would later be applied, and this was one reason the information later work needed was lost. It stored minor fixes with the same weight as any other request, turned task-specific requirements into personal preferences without the condition under which they held, and grouped related requests apart from their shared purpose. Many memory systems likewise construct memory from incoming interactions, deciding what to extract and retain as those interactions occur~\cite{chhikara2025mem0,xu2025amem,park2023generative,zhong2024memorybank}. For an agent that collaborates with a user across sessions, however, what should be applied together may span several interactions, while a single interaction may contain a directive whose conditions and priority need to remain attached to it.

We therefore suggest organizing memory around units of application: what the agent should carry forward and use together in a particular situation. Such a unit may be a set of related requests or a single specific detail. Existing systems already attach structure to each memory, such as confidence and the reasoning behind a proposition~\cite{shaikh2025creating}, keywords, tags, and links between notes~\cite{xu2025amem}, or the period during which a fact holds~\cite{rasmussen2025zep}, and users can supply context about themselves and their projects in advance~\cite{palani2025orchid}. Our findings suggest attributes that could help users judge memories and guide their application. Each unit would carry the condition under which it applies, since participants' preferences held in some contexts and not others~\cite{kim2025cupid}, whereas memory systems typically store them as context-free assertions~\cite{ding2026alwayson}. It would carry the interactions it was inferred from, so that a memory can be judged by what produced it. And its priority would reflect the user's judgments rather than rely solely on model-rated importance~\cite{park2023generative} or frequency, whose meaning participants did not agree on. A memory could then be drawn on when its situation arises rather than as a standing trait, keeping the details needed to act on it, a rule with its numbers and a mood with its reference.

Distinguishing what to preserve, and on what basis, according to the type of information, first requires understanding what the user means by their own expressions. Participants wanted the meaning of the expressions they used to be remembered, yet when the agent stored them based on its own interpretation, it sometimes stored mistaken preferences. Language models tend to presume common ground rather than ask what a user means~\cite{shaikh2024grounding}, and visual qualities are often hard to put into words, so a user's term and the system's reading of it can diverge~\cite{chung2023promptpaint}. Memories of the user's vocabulary therefore need to be designed to work as a basis for interpreting the meaning of an expression before a new memory is constructed, a grounding step that many memory systems lack~\cite{kim2026metaphors}. Representations of common ground built for later use, such as session summaries, have been found to drop what a later reference depends on~\cite{mohapatra2026frame}, and our findings point to what a vocabulary memory must retain. Each expression could be linked to the contexts of use and correction in which its meaning became apparent, much as conversational partners settle on what a term refers to and keep to it~\cite{brennan1996conceptual}. Having the agent consult these links together with the context of a new request could then give it a basis for judging what to remember as which type of information and which details to preserve.

\subsection{Balancing Intervention against the Burden of Inspection}

Our findings suggest that inspecting an agent's memory served participants not only to correct it but also to reflect, a value long found in reviewing records of one's own history~\cite{sellen2010beyond, peng2026designtrace}. Where users shown an agent's inferences about themselves have so far judged their accuracy and acceptability~\cite{shaikh2025creating, monteiro2026llm}, our participants, seeing the memory in the course of collaboration, went further into how to work with the agent. Seeing the memory made preferences visible that they had not recognized and raised the question of how an uncertain preference should be remembered, and learning what was remembered and how led them to shape what they put into memory before and during a session. As memory accumulated, inspecting it became a burden that participants wanted reduced, but reducing it may also leave less room for such reflection.

The review was not, however, the only place where participants acted on memory. In the review after every session, they deactivated memories they found unnecessary or incorrect, and outside it, they shaped what would enter memory, in pre-session notes and in how they phrased requests. This is consistent with memory controls being used sparingly in deployment~\cite{jiang2026recallbot} and with users shaping what an agent retrieves by splitting conversations rather than editing memories~\cite{jones2026storage}. Participants wanted to act the moment a result departed from what they expected, while still knowing why they had made the request, rather than in a review where they had to find the memory and recall the reason. Rather than a lack of interest in control, our study suggests that the operations offered and the points at which users wanted to act did not coincide. Intervention during work could therefore move from the artifact or conversation where the user noticed a problem to the memories behind it, where, as participants asked, they could correct wording that overgeneralizes, limit a request to its project, or mark a repeated request to fix an error so it is not stored as a preference.

Our findings also show that most participants wanted the agent to take on some or all of the inspection and correction, updating its memory in light of later sessions or recognizing a recurring failure on its own, since intervening during the work still depends on the user noticing a problem. Within the bounds of delegation the user sets~\cite{kim2026metaphors}, systems could check for conflicting conditions, accumulating similar memories, and interpretations at odds with later interaction, and correct them or propose adjustments. The agent could ask only when it cannot tell what the user wants or how widely a change should apply~\cite{vaithilingam2025semantic,shaikh2025creating}, with the frequency and detail of such questions adjustable, since confirming every step would return users to the inspection they wanted to delegate. Since even those who wanted automatic correction wanted to be told what changed, systems could summarize corrections, changes to where a memory applies, and deactivations with the feedback that prompted them, let users restore a previous state, and link each change to how the memory is drawn on later so that users can see whether it had the intended effect. Managing memory could thus become a process in which the agent carries out routine checking and updating while the user sets the direction when needed and revisits it later.

\subsection{Limitations and Future Work}
Our study has two main limitations. First, \sysname{} adopts one particular memory architecture, and we used it as a probe to elicit users' judgments on mismatches in its memory rather than to evaluate its design, so our findings characterize what users judge a memory on. Although this architecture draws on memory systems in use that must infer and summarize what they keep~\cite{chhikara2025mem0,xu2025amem,zhong2024memorybank}, it may not represent all of them, and findings such as where and how often participants found mismatches may be specific to \sysname{}'s design. \sysname{} created a memory for each interaction record rather than consolidating new information into existing memories~\cite{chhikara2025mem0}, which may have affected the generalizations participants reported and the burden of inspecting memory. Its conversion of images into text descriptions, which can lose visual detail~\cite{shi2025brickify}, and its forgetting, tuned to begin within the two-week study, may likewise have shaped what participants found missing from memory. Our system presented memory to users as clusters with generated summaries, a design choice for browsing a growing store rather than an established practice. Participants' judgments of clusters may thus have depended on how memories were grouped. \sysname{} also offered only activation and deactivation of whole memories, which may have shaped how participants intervened. Future work should examine other memory architectures and interfaces to see which of these findings hold beyond \sysname{}.

Second, nine sessions over two weeks fall short of the months over which memory accumulates in practice, and the required per-session review likely made memory more salient than in everyday use. Many participants first recognized some of their preferences in that review, and the changes they made outside it, in pre-session notes and in how they phrased requests, followed from what it had shown them. The burden of inspection and the wish to delegate it were likewise reported in a review after every session, and the deactivations we counted describe what participants did when asked to review, rather than how often users intervened unprompted. Nevertheless, compared with prior studies of intervention that gave participants prepared memories or a single day of their own use, this design let us observe memory accumulating from participants' own work and their judgments on it session after session. Without a comparison condition, however, the rise in ratings across sessions cannot be attributed to memory. We call for future work on how these judgments hold over longer collaboration in users' ongoing projects, with intervention left to their initiative.
\section{Conclusion}
In this paper, we examined what users want an agent to remember in design collaboration across sessions and how they intervene in its memory as it accumulates. We developed \sysname{}, a technology probe in which users collaborate with an agent on visual interface design across multiple sessions. Through a two-week, nine-session study with 20 participants, we found that participants wanted the agent to remember not only what they preferred and how they worked but also the conditions under which each memory applied and its priority. The memory the agent built departed from this, generalizing their actions beyond the context that produced them and losing the specifics they wanted kept, and participants could not tell whether a memory had been applied. They struggled to decide which memories were unnecessary. Based on these findings, we discussed surfacing how memory shapes the work, structuring memory around how it is applied, and balancing intervention against the burden of inspection. We hope this research contributes to the design of agent memory that users can inspect, judge, and shape in design collaboration across sessions.

\begin{acks}
We thank our participants for their engagement and the anonymous reviewers for their thoughtful comments and suggestions.
\end{acks}

\bibliographystyle{ACM-Reference-Format}
\bibliography{contents/10bibliography}

\appendix
\raggedbottom
\section{Memory Architecture Details}
\label{app:memory}

\subsection{Retention-Based Forgetting and Duplicate Deactivation}
\label{app:retention}

Each unit memory $m_i$ in the store $\mathcal{M}$ has a retention value $r_i \in [0, 1]$, initialized to $r_0$, and a retrieval count $n_i$, initialized to $0$. The active memories are $\mathcal{A} = \{m_i \in \mathcal{M} : r_i > 0,\ m_i \notin \mathcal{D}\}$, where $\mathcal{D}$ is the set of memories deactivated as duplicates. We write $A = |\mathcal{A}|$ and $N = |\mathcal{M}|$.

\subsubsection{Retention Adjustment by Retrieval}
For each user message $t$, retrieval selects the top $k$ active memories, $\mathcal{R}_t \subseteq \mathcal{A}$. Retention then rises for the retrieved memories and falls for the others~\cite{zhong2024memorybank, kang2025memory}:
\[
r_i \leftarrow
\begin{cases}
\min\bigl(1,\ r_i + \eta/\sqrt{n_i + 1}\bigr) & \text{if } m_i \in \mathcal{R}_t,\\
\max\bigl(0,\ r_i - d\bigr) & \text{if } m_i \in \mathcal{A} \setminus \mathcal{R}_t,
\end{cases}
\]
where $\eta$ is the reinforcement gain and $d$ is the decay. After the update, $n_i \leftarrow n_i + 1$ for each $m_i \in \mathcal{R}_t$. The decay keeps $A$ near a target $T = \lfloor T_0 + \beta N \rfloor$~\cite{kang2025memory}:
\[
d =
\begin{cases}
\lambda\sqrt{A/T} & \text{if } A < T,\\
\lambda + (\lambda_{\max} - \lambda)\min\bigl(1,\ (A - T)/\kappa\bigr) & \text{if } A \ge T,
\end{cases}
\]
where $\lambda$ is the base decay, $\lambda_{\max}$ is the maximum decay, and $\kappa$ is the excess over the target at which the maximum is reached. In the study, $r_0 = 0.5$, $k = 10$, $\eta = 0.04$, $\lambda = 0.009$, $\lambda_{\max} = 0.018$, $T_0 = 40$, $\beta = 0.4$, and $\kappa = 50$.

\subsubsection{Timing of Forgetting}
A memory would fall from $r_0$ to $0$ in about 56 messages only if it were never retrieved and $d$ stayed at $\lambda$. In the study, how soon memories reached $0$ depended on three conditions:
\begin{itemize}
  \item Memories formed during a session enter the store only when it ends, so the first main session drew only on the active memories from the practice session and from the pre-session note written before it, 11.8 per participant on average.
  \item Each retrieval raises a memory's retention, and while $A \le k$, every active memory is retrieved for each message and none decays. This held throughout the first main session for 6 of the 20 participants.
  \item While $A < T$, $d$ stays below $\lambda$.
\end{itemize}
With 19.2 messages ($SD = 6.0$) and 24.5 new memories per session on average (220.2 by the end of the study), a memory that is never retrieved reaches $0$ during the fourth session if stored in the first, and during the fifth if stored in the second. Forgetting began in the fourth or fifth session for 14 of the 20 participants, in the third for four who had sent more messages in the first two sessions, and later for two.

\subsubsection{Retention Adjustment by User Actions}
A thumbs-up or thumbs-down on the agent's response to message $t$ changes the retention of each $m_i \in \mathcal{R}_t \cap \mathcal{A}$~\cite{sun2026hmem}:
\[
r_i \leftarrow \min\bigl(1,\ \max(0,\ r_i + \delta_t)\bigr),
\qquad
\delta_t =
\begin{cases}
\delta^{+} & \text{for a thumbs-up},\\
-\delta^{-} & \text{for a thumbs-down},
\end{cases}
\]
with $\delta^{+} = 0.04$ and $\delta^{-} = 0.08$ in the study. Deactivating or reactivating $m_i$ in the Memory UI~\cite{huang2023memory} sets
\[
r_i \leftarrow
\begin{cases}
0 & \text{on deactivation},\\
r_0 & \text{on reactivation, with } \mathcal{D} \leftarrow \mathcal{D} \setminus \{m_i\}.
\end{cases}
\]

\subsubsection{Deactivation of Duplicates}
Let $\mathcal{S} \subseteq \mathcal{M}$ be the memories created in a session. When the session ends, each $m_i \in \mathcal{S}$ is compared with every other $m_j \in \mathcal{A}$ by the cosine similarity of their embeddings $\mathbf{e}_i$ and $\mathbf{e}_j$ against a threshold $\theta$~\cite{chhikara2025mem0}:
\[
\cos(\mathbf{e}_i, \mathbf{e}_j) \ge \theta
\;\Longrightarrow\;
\mathcal{D} \leftarrow \mathcal{D} \cup \{m_\ell\},
\qquad
\ell = \operatorname*{arg\,min}_{\ell' \in \{i, j\}} \, (r_{\ell'}, n_{\ell'}),
\]
where $(r, n)$ is compared lexicographically, so the memory with the lower retention, or with fewer retrievals if retention is equal, is deactivated. In the study, $\theta = 0.92$. Memories in $\mathcal{D}$ remain in $\mathcal{M}$, where users can inspect and reactivate them~\cite{kay2013creating}. In the study, every memory added to $\mathcal{D}$ belonged to $\mathcal{S}$.

\section{Additional Quantitative Results}

\subsection{Memory States over the Sessions}
\begin{figure}[h]
  \centering
  \includegraphics[width=0.48\textwidth]{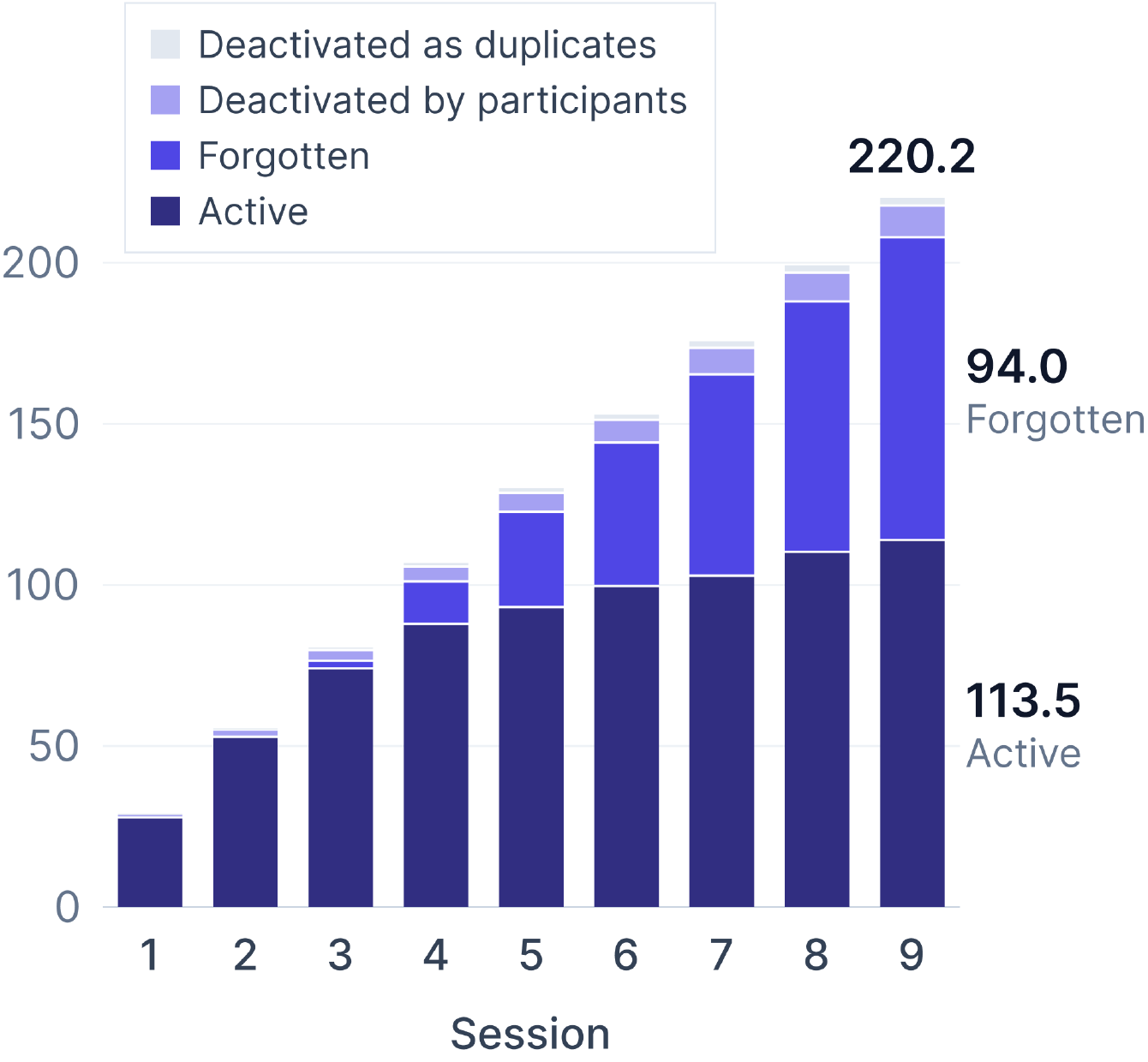}
  \caption{Unit memories per participant stored from the first session up to each session, by their state at the end of that session (means over the 20 participants).}
  \Description[Stacked bar chart of how stored memories split into active, forgotten, and deactivated over the nine sessions]{Stacked bar chart with one bar for each of sessions 1 to 9, showing the mean number of unit memories per participant stored up to that session, split into active, forgotten, deactivated by participants, and deactivated as duplicates. The total rises steadily from 28.9 after session 1 to 220.2 after session 9. Active memories rise to 87.5 by session 4 and then only to 113.5 (51.6\% of the store) by session 9. Forgotten memories first appear in session 3 and reach 94.0 (42.7\%) by session 9. Memories deactivated by participants reach 9.9 and duplicates 2.9.}
  \label{fig:memory_states}
\end{figure}
\begin{table}[h]
  \centering
  \caption{Unit memories stored from the first session up to each session, by their state at the end of that session (totals over the 20 participants; Figure~\ref{fig:memory_states} shows the means). Deactivated counts memories deactivated by participants, and Duplicate those deactivated as duplicates.}
  \label{tab:memory_states_by_session}
  \begin{tabular}{rrrrrr}
    \toprule
    Session & Active & Forgotten & Deactivated & Duplicate & Total \\
    \midrule
    1 & 546 & 0 & 24 & 7 & 577 \\
    2 & 1,048 & 0 & 46 & 14 & 1,108 \\
    3 & 1,473 & 47 & 67 & 24 & 1,611 \\
    4 & 1,749 & 264 & 92 & 31 & 2,136 \\
    5 & 1,854 & 592 & 116 & 37 & 2,599 \\
    6 & 1,984 & 892 & 140 & 39 & 3,055 \\
    7 & 2,048 & 1,250 & 165 & 47 & 3,510 \\
    8 & 2,197 & 1,554 & 178 & 52 & 3,981 \\
    9 & 2,270 & 1,879 & 197 & 57 & 4,403 \\
    \bottomrule
  \end{tabular}
\end{table}

Figure~\ref{fig:memory_states} shows how the unit memories came to be active, forgotten, or deactivated over the sessions, and Table~\ref{tab:memory_states_by_session} gives the counts. No memory was forgotten in the first two sessions; forgetting began in the third and grew from the fourth (Appendix~\ref{app:retention}). The number of active memories per participant rose from 87.5 to 113.5 between the fourth and the ninth session, while the store grew from 106.8 to 220.2. Of the 60 memories \sysname{} deactivated as duplicates, participants reactivated three during the review (P2, P4, P7). These are counted as active, and one of them was later forgotten.

\subsection{Memory States by Record Type}
\begin{table*}[h]
  \centering
  \caption{Unit memories by record type ($N = 4{,}403$; bold rows) and their state at the end of the study, with conversation records broken down by the type of the message they were formed from ($N = 3{,}452$ messages). Parenthesized percentages are of all messages and of all memories, respectively; state percentages are within each row, and the four states are mutually exclusive.}
  \label{tab:memory_states_by_message}
  \begin{tabular}{lrrrrrr}
    \toprule
    Record & Messages $n$ (\%) & Memories $n$ (\%) & \multicolumn{4}{c}{State at end of study (\%)} \\
    \cmidrule(lr){4-7}
    & & & Active & Forgotten & User-deact. & Dup. \\
    \midrule
    \textbf{Conversation} & 3,452 (100) & \textbf{3,392 (77.0)} & 52.7 & 41.1 & 4.7 & 1.5 \\
    \quad Revise mockup & 1,479 (42.8) & 1,470 (33.4) & 47.9 & 46.4 & 4.1 & 1.6 \\
    \quad Generate mockup & 456 (13.2) & 449 (10.2) & 66.6 & 24.7 & 5.8 & 2.9 \\
    \quad Free conversation & 383 (11.1) & 383 (8.7) & 48.8 & 42.0 & 7.3 & 1.8 \\
    \quad Search references & 367 (10.6) & 363 (8.2) & 53.7 & 42.4 & 3.6 & 0.3 \\
    \quad Generate style & 319 (9.2) & 314 (7.1) & 54.1 & 39.8 & 5.4 & 0.6 \\
    \quad Revise brief & 145 (4.2) & 144 (3.3) & 59.7 & 37.5 & 1.4 & 1.4 \\
    \quad Generate brief & 132 (3.8) & 131 (3.0) & 62.6 & 32.8 & 3.8 & 0.8 \\
    \quad Revise style & 79 (2.3) & 78 (1.8) & 52.6 & 41.0 & 5.1 & 1.3 \\
    \quad Add design idea$^{a}$ & 66 (1.9) & 0 & --- & --- & --- & --- \\
    \quad Agent failed to respond & 26 (0.8) & 6 (0.1) & 16.7 & 83.3 & 0.0 & 0.0 \\
    \quad Attached style image$^{b}$ & --- & 32 (0.7) & 62.5 & 31.2 & 6.2 & 0.0 \\
    \quad Unlogged turns$^{c}$ & --- & 22 (0.5) & 9.1 & 72.7 & 9.1 & 9.1 \\
    \addlinespace
    \textbf{Action} & --- & \textbf{399 (9.1)} & 48.1 & 46.9 & 4.3 & 0.8 \\
    \quad Delete a reference & --- & 207 (4.7) & 38.6 & 55.1 & 5.3 & 1.0 \\
    \quad Select the final design & --- & 178 (4.0) & 60.1 & 37.6 & 2.2 & 0.0 \\
    \quad Delete a design idea & --- & 14 (0.3) & 35.7 & 42.9 & 14.3 & 7.1 \\
    \addlinespace
    \textbf{Feedback} & --- & \textbf{370 (8.4)} & 32.7 & 63.0 & 3.8 & 0.5 \\
    \quad Thumbs-up & --- & 187 (4.2) & 40.6 & 54.0 & 4.8 & 0.5 \\
    \quad Thumbs-down & --- & 183 (4.2) & 24.6 & 72.1 & 2.7 & 0.5 \\
    \addlinespace
    \textbf{Pre-session note} & --- & \textbf{242 (5.5)} & 70.2 & 27.3 & 2.5 & 0.0 \\
    \midrule
    Total & 3,452 (100) & 4,403 (100) & 51.6 & 42.7 & 4.5 & 1.3 \\
    \bottomrule
  \end{tabular}
  \begin{minipage}{\linewidth}
    \smallskip\footnotesize
    $^{a}$Messages that invoked \texttt{/add-idea}, which are not encoded into memory. $^{b}$Additional memories formed from style images attached to messages, beyond the memory of the turn itself. $^{c}$Memories from one session whose message log is incomplete.
  \end{minipage}
\end{table*}
Table~\ref{tab:memory_states_by_message} breaks the 4,403 unit memories down by the record they were formed from, with conversation records further divided by the type of message, and lists the state of each group at the end of the study. Each conversation turn was encoded into one unit memory, so message and memory counts correspond closely but not exactly (3,452 messages, 3,392 memories), as requests to add a design idea and most turns the agent failed to answer were not encoded. End-of-study states differed across record types. Pre-session records remained active the most (70.2\%) and feedback records the least (32.7\%), with memories from thumbs-down votes forgotten more often than those from thumbs-up votes (72.1\% against 54.0\%), and among conversation records, memories from generation requests remained active more often than those from revision requests (66.6\% vs.\ 47.9\% for mockups). 

\subsection{Session-Level Ratings}
\begin{table*}[h]
  \centering
  \caption{Session-level ratings (1--7) and their change across sessions. $\beta$ is the estimated change per session from a linear mixed model with session as a fixed effect and by-participant random intercepts and slopes (20 participants, 180 responses). Question numbers refer to Table~\ref{tab:survey-questions}.}
  \label{tab:ratings}
  \begin{tabular}{lcccc}
    \toprule
    Item & $M$ & $SD$ & $\beta$ [95\% CI] & $p$ \\
    \midrule
    (Q1) Understanding of way of working & 4.68 & 1.63 & 0.19 [0.08, 0.30] & $<.001$ \\
    (Q2) Understanding of design preferences & 4.69 & 1.65 & 0.20 [0.11, 0.29] & $<.001$ \\
    (Q3) Ease of collaboration & 4.07 & 1.88 & 0.25 [0.16, 0.34] & $<.001$ \\
    (Q10) Perceived accuracy of memory & 5.07 & 1.20 & 0.09 [0.02, 0.16] & .016 \\
    \bottomrule
  \end{tabular}
\end{table*}

Table~\ref{tab:ratings} lists the mean and standard deviation of the four session-level ratings and the estimated change per session from the linear mixed models reported in Section~\ref{sec:descriptive_statistics}.

\subsection{Information Types by Session and Mismatch Type}
\begin{table*}[h]
  \centering
  \small
  \caption{Number of participants (of 20) whose Q4 response (Table~\ref{tab:survey-questions}) in each session's memory review included each category and type of information in Table~\ref{tab:memory-types}. The totals equal S in that table. A response could include more than one type, so the types of a category need not sum to the category.}
  \label{tab:information-types-by-session}
  \begin{tabular}{lrrrrrrrrr@{\hspace{1.8em}}r}
    \toprule
    & \multicolumn{9}{c}{Session} & \\
    \cmidrule(lr){2-10}
    Category and type & 1 & 2 & 3 & 4 & 5 & 6 & 7 & 8 & 9 & Total \\
    \midrule
    \textbf{User information} & 7 & 11 & 9 & 7 & 4 & 4 & 7 & 7 & 5 & 61 \\
    \quad User design preferences & 4 & 8 & 4 & 6 & 2 & 3 & 3 & 4 & 2 & 36 \\
    \quad User work practices & 5 & 3 & 4 & 2 & 1 & 1 & 3 & 2 & 2 & 23 \\
    \quad User vocabulary & 2 & 2 & 2 & 0 & 2 & 1 & 4 & 1 & 1 & 15 \\
    \midrule
    \textbf{Agent directives} & 13 & 10 & 11 & 11 & 14 & 13 & 12 & 13 & 11 & 108 \\
    \quad Design directives & 5 & 4 & 6 & 6 & 8 & 9 & 5 & 9 & 6 & 58 \\
    \quad Collaboration directives & 6 & 5 & 4 & 7 & 5 & 9 & 8 & 3 & 5 & 52 \\
    \quad Communication directives & 5 & 6 & 3 & 3 & 5 & 1 & 4 & 2 & 2 & 31 \\
    \midrule
    \textbf{Agent failures} & 7 & 8 & 7 & 7 & 9 & 4 & 6 & 6 & 7 & 61 \\
    \bottomrule
  \end{tabular}
\end{table*}

\begin{table*}[h]
  \centering
  \small
  \caption{Number of participants (of 20) whose Q6 or Q7 response (Table~\ref{tab:survey-questions}) in each session's memory review included each type and subtype of mismatch in Table~\ref{tab:memory-mismatches}. The totals equal S in that table. A response could include more than one subtype, so the subtypes of a type need not sum to the type.}
  \label{tab:mismatches-by-session}
  \begin{tabular}{lrrrrrrrrr@{\hspace{1.8em}}r}
    \toprule
    & \multicolumn{9}{c}{Session} & \\
    \cmidrule(lr){2-10}
    Type and subtype & 1 & 2 & 3 & 4 & 5 & 6 & 7 & 8 & 9 & Total \\
    \midrule
    \textbf{Incorrect memories} & 8 & 10 & 12 & 8 & 10 & 9 & 9 & 10 & 7 & 83 \\
    \quad Misinterpreted intent or behavior patterns & 7 & 5 & 7 & 5 & 8 & 7 & 6 & 8 & 5 & 58 \\
    \quad Misunderstood user vocabulary & 1 & 3 & 1 & 1 & 1 & 1 & 1 & 0 & 0 & 9 \\
    \quad Mismatched grouping & 0 & 2 & 4 & 2 & 1 & 1 & 3 & 2 & 2 & 17 \\
    \midrule
    \textbf{Unnecessary memories} & 8 & 7 & 7 & 7 & 6 & 5 & 8 & 5 & 6 & 59 \\
    \quad Low-priority information & 5 & 4 & 2 & 4 & 6 & 2 & 3 & 3 & 4 & 33 \\
    \quad Condition-specific information & 3 & 4 & 5 & 2 & 0 & 3 & 5 & 1 & 1 & 24 \\
    \quad Unwanted repetition & 0 & 0 & 0 & 1 & 0 & 0 & 0 & 1 & 1 & 3 \\
    \midrule
    \textbf{Missing memories} & 7 & 9 & 8 & 4 & 5 & 7 & 7 & 8 & 7 & 62 \\
    \quad Lost specifics & 5 & 4 & 2 & 4 & 2 & 3 & 5 & 5 & 6 & 36 \\
    \quad Uncaptured information & 1 & 3 & 4 & 1 & 1 & 3 & 1 & 0 & 0 & 14 \\
    \quad Stored but forgotten or overlooked & 1 & 2 & 2 & 0 & 2 & 2 & 1 & 3 & 1 & 14 \\
    \bottomrule
  \end{tabular}
\end{table*}
\begin{table*}[h]
  \centering
  \small
  \setlength{\tabcolsep}{5pt}
  \caption{Number of sessions (of 180) in which a participant's Q6 or Q7 response (Table~\ref{tab:survey-questions}) reported each type of mismatch about each type of information in Table~\ref{tab:memory-types}. A session can count in several columns, so a row need not sum to $n$, the number of sessions with that mismatch about any type.}
  \label{tab:mismatches-by-information-type}
  \begin{tabular}{lrrrrrrr@{\hspace{2.4em}}r}
    \toprule
    & \multicolumn{3}{c}{User information} & \multicolumn{3}{c}{Agent directives} & \multicolumn{1}{c}{Agent failures} & \\
    \cmidrule(lr){2-4} \cmidrule(lr){5-7} \cmidrule(lr){8-8}
    Type and subtype & Pref. & Practices & Vocab. & Design & Collab. & Comm. & & $n$ \\
    \midrule
    \textbf{Incorrect memories} & 14 & 13 & 0 & 25 & 10 & 2 & 29 & 82 \\
    \quad Misinterpreted intent or behavior patterns & 6 & 9 & 0 & 18 & 7 & 0 & 24 & 57 \\
    \quad Misunderstood user vocabulary & 6 & 1 & 0 & 0 & 0 & 0 & 2 & 9 \\
    \quad Mismatched grouping & 2 & 4 & 0 & 7 & 3 & 2 & 3 & 17 \\
    \midrule
    \textbf{Unnecessary memories} & 9 & 5 & 0 & 20 & 3 & 2 & 23 & 57 \\
    \quad Low-priority information & 6 & 2 & 0 & 5 & 1 & 2 & 20 & 33 \\
    \quad Condition-specific information & 2 & 2 & 0 & 15 & 2 & 0 & 2 & 23 \\
    \quad Unwanted repetition & 1 & 1 & 0 & 1 & 0 & 0 & 1 & 2 \\
    \midrule
    \textbf{Missing memories} & 12 & 15 & 3 & 20 & 5 & 3 & 5 & 61 \\
    \quad Lost specifics & 6 & 8 & 3 & 12 & 3 & 2 & 2 & 35 \\
    \quad Uncaptured information & 2 & 2 & 0 & 4 & 2 & 1 & 3 & 14 \\
    \quad Stored but forgotten or overlooked & 4 & 5 & 0 & 5 & 0 & 0 & 0 & 14 \\
    \bottomrule
  \end{tabular}
\end{table*}

Table~\ref{tab:information-types-by-session} shows how many participants in each of the nine sessions wanted each type of information remembered, and Table~\ref{tab:mismatches-by-session} shows how many reported each type of mismatch. Table~\ref{tab:mismatches-by-information-type} breaks the cross-tabulation of mismatch types and information categories in Figure~\ref{fig:mismatch-summary} down by the seven types of information.

\clearpage
\onecolumn
\section{Missions and Participant Outputs}
\label{app:mission}

\begin{figure}[H]
  \centering \includegraphics[width=\textwidth,height=0.8\textheight,keepaspectratio]{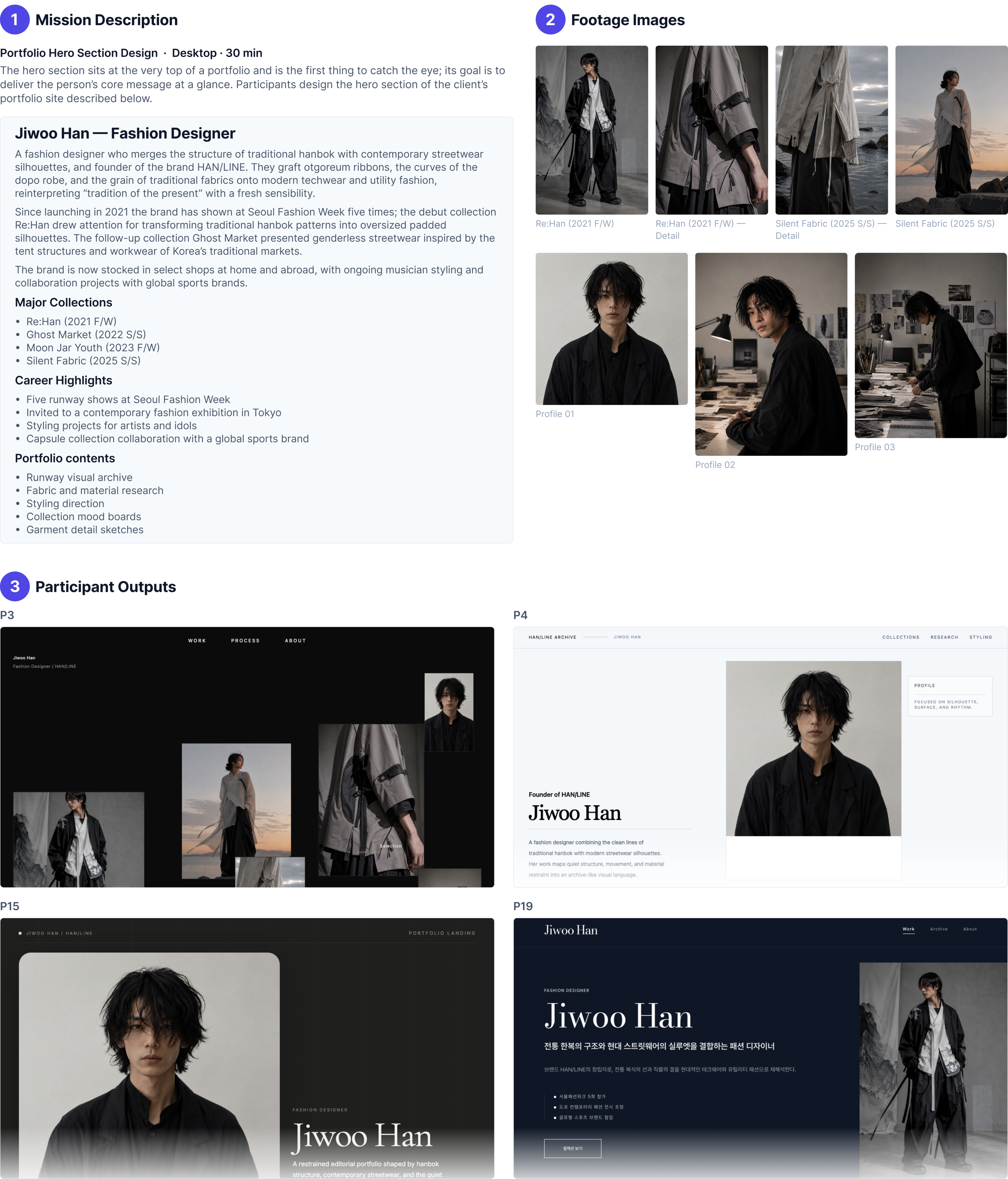}
  \caption{One of the nine missions provided to participants (Portfolio Hero Section Design · Jiwoo Han): (1) the mission description as shown to participants; (2) the footage images provided with it; and (3) the example screen of four participants' final designs.}
  \Description[One example mission with its materials and four participant outputs]{Part 1, Mission Description, shows the brief for a Portfolio Hero Section Design mission, a 30-minute desktop task: designing the hero section of a portfolio site for Jiwoo Han, a fashion designer merging traditional hanbok structure with contemporary streetwear, with the client's collections, career highlights, and portfolio contents listed. Part 2, Footage Images, shows the seven provided photographs for the mission: four collection looks and three profile portraits of the designer. Part 3, Participant Outputs, shows the final hero-section designs of participants P3, P4, P15, and P19, each a large-type landing page built from the same portraits but differing in layout, tone, and typography.}
  \label{fig:appendix-a}
\end{figure}

\begin{table*}[t]
  \caption{The nine missions provided to participants. Each of the three visual interface design task types was paired with three different clients, and each participant completed one mission per session in a random order.}
  \label{tab:missions}
  \small
  \begin{tabularx}{\textwidth}{@{}p{3.4cm} l X@{}}
    \toprule
    \textbf{Task type} & \textbf{Client} & \textbf{Summary} \\
    \midrule
    \multirow{3}{=}{Startup Landing Page (desktop)}
      & Luna & AI sleep-coaching service that analyzes sleep patterns and daily condition to coach a personalized bedtime routine. \\
      & Daymood & Emotional-care service that analyzes patterns from short daily mood logs and suggests mental wellness routines. \\
      & Verdant & Plant-care service that diagnoses a houseplant from a photo and provides personalized watering and nutrition routines. \\
    \midrule
    \multirow{3}{=}{Portfolio Hero Section (desktop)}
      & Daniel Park & Film director who translates urban nights and human solitude into cinematic language. \\
      & Jiwoo Han & Fashion designer presenting collections that fuse the lines of hanbok with streetwear sensibilities. \\
      & Seojin Oh & Fine dining chef serving tasting courses that reinterpret Korean ingredients through French technique. \\
    \midrule
    \multirow{3}{=}{E-commerce Product Listing (mobile)}
      & Skein & Knitwear-focused store that organizes seasonal knits, cardigans, and vests by gauge and material. \\
      & Tilt & Daily-accessories store dedicated to small fashion items such as hats, socks, belts, and mufflers. \\
      & 4AM & Retro street brand curating vintage graphic apparel that reinterprets the hip-hop mood of the '90s--'00s. \\
    \bottomrule
  \end{tabularx}
\end{table*}

\end{document}